# END-CUT PREFERENCE IN REGRESSION TREES AND CHANGE-POINT TESTS: MECHANISM AND CORRECTION

Danil Fedchenko

Department of Economics, The University of Melbourne

Most recent version: December 2026

Tests for a change point (structural break) and the regression tree algorithm (CART) divide a sample into two parts by maximizing a contrast between them over all possible divisions. Under the null of no break the maximum diverges and the maximizer concentrates near the ends of the sample, a phenomenon known as the end-cut preference. For structural break testing this means that fixed critical values cannot be used and small breaks are hard to date; for trees it produces unbalanced nodes, which slow down convergence. The cause of this behavior is correlation: the values of the statistic are nearly uncorrelated near the ends of the sample and highly correlated near the middle, so the ends offer many more effectively distinct candidates and are more likely to host the maximizer. As a result, the maximum over a region receives an additive boost that is larger near the ends. The paper proposes an additive penalty that offsets this boost and makes the distribution of the maximizer under the null close to uniform. The penalized maximum has a nondegenerate limiting distribution, so testing with fixed critical values is possible without trimming the sample or tuning parameters. The penalized test has good power against breaks anywhere in the sample, and in trees the penalty restores polynomial rates of uniform convergence.

Contact: danilfedchenko@unimelb.edu.au

# 1. INTRODUCTION

Consider the following problem. Let $\{(x_i, y_i), i = 1, ..., n\}$ be a sample of observed data. The goal is to detect whether the distribution of $y_i$ changes along the ordering of the sample by $x_i$ and, if so, to estimate the point of change. For example, $x_i$ may be time, in which case the problem is to detect whether the distribution of $y_i$ changes over time. This problem is known as testing for a change point or a structural break, and its investigation dates back to Page (1955), Quandt (1958), Quandt (1960), Chernoff and Zacks (1964) and Hinkley (1970).

A common approach to the problem is to consider all possible change points and pick the one that divides the sample into two parts that differ the most. Formally, let $y_{(1)}, ..., y_{(n)}$ be the values $y_i$ ordered by $x_i$. A division at $k$ splits the sample into the left subsample $\left\{y_{(1)}, ..., y_{(k)}\right\}$ and the right subsample $\left\{y_{(k+1)}, ..., y_{(n)}\right\}$; denote their sample averages by $\bar{y}_L$ and $\bar{y}_R$, and let $\bar{y} := \frac{1}{n} \sum_{i=1}^{n} y_i$ and $\hat{\sigma}^2 := \frac{1}{n} \sum_{i=1}^{n} (y_i - \bar{y})^2$. How different the two parts are can be measured by some contrast. The contrast studied in this paper is the standardized difference in means of the two subsamples:

$$R(k) := \frac{\bar{y}_L - \bar{y}_R}{\hat{\sigma}\sqrt{1/k + 1/(n-k)}}, \tag{1}$$

for $1 \leq k \leq n - 1$. The contrast can be written as a function of the cumulative sums $\sum_{i=1}^{k} y_{(i)}$, which is why statistics of this form are called CUSUM statistics (Page (1955), Csörgő and Horváth (1997)). It targets changes in the mean: for a given $k$, $R^2(k)$ is the Lagrange multiplier statistic for equality of the means of the two subsamples under equal variances. In the change point problem, however, the change point is not given and has to be inferred from the data. A natural estimator is then the index that maximizes the absolute contrast over all divisions,

$$\hat{k} \in \arg\max_{1 \leq k \leq n-1} |R(k)|, \tag{2}$$

and the maximum value,

$$\hat{R} := \max_{1 \leq k \leq n-1} |R(k)|, \tag{3}$$

is a natural test statistic.

The same objects implicitly arise in classification and regression trees (CART, Breiman et al. (1984)). In that setting, the left and right subsamples are defined by a covariate $x_i$ and a threshold $\tau$: the left subsample is $\{i : x_i \leq \tau\}$ and the right one is $\{i : x_i > \tau\}$. The CART algorithm selects a covariate and a threshold and thus recursively partitions the sample into two parts until a stopping criterion is met. Although in the original formulation of the algorithm by Breiman et al. (1984) the split is chosen to maximize a criterion called the impurity reduction rather than $|R(k)|$, Proposition 1 below shows that this criterion is a monotone transformation of $R^2(k)$. Therefore the maximizers of the two objectives coincide, and exactly the same tree is constructed by maximizing $|R(k)|$ at each step and splitting the sample at its maximizer. These two empirical settings motivate this study of the joint asymptotic behavior of $\left(\hat{R}, \hat{k}\right)$.

Under the null of no change, the maximum $\hat{R}$ diverges to infinity and the maximizer $\hat{k}$ converges in probability to the ends of the sample (Andrews (1993), Corollary 1 and Section 5.2). The latter was shown earlier by Breiman et al. (1984) for trees, who called the phenomenon *end-cut preference*. As a result, $\hat{R}$ cannot be used for testing with fixed critical values, breaks that are statistically small but economically meaningful are hard to date (Baek (2024)), and trees contain regions with too few observations for accurate estimation, which slows down the convergence of the tree estimator (Cattaneo, Klusowski, and Yu (2025)).

The literature offers remedies for the consequences above, but explanations of the causes of such behavior are scarce. The divergence of $\hat{R}$ is addressed either by trimming the ends of the sample, that is, by using $\max_{\alpha n \leq k \leq (1-\alpha)n} |R(k)|$ for some $\alpha \in (0, 1/2)$, as in Andrews (1993), or by subtracting a diverging centering term from (3) (Yao and Davis (1986), Csörgő and Horváth (1997)). Both approaches yield nondegenerate limiting distributions, but neither changes the behavior of the maximizer, which still favors the ends of the admissible range. In recent work, Baek (2024) (p. 97) attributes the end-cut preference to the large variance of $R(k)$ near the ends of the sample and proposes to multiply $|R(k)|$ by weights that decrease toward the ends. However, since $R(k)$ is standardized, its variance is constant for all $k$. It, therefore, cannot explain the phenomenon.

The results of this paper fall into two parts: the first is the explanation of the mechanism behind the end-cut preference, and the second is its correction based on understanding the causes. This paper argues that the end-cut preference is caused by correlation, not variance: $R(k)$ and $R(k+1)$ are almost perfectly correlated when $k$ is near the middle of the sample and markedly less correlated when $k$ is near the ends. This occurs because moving one observation from the left to the right subsample changes $R(k)$ by much when either subsample is small and by little when both are large. As a result, the end regions contain many more effectively distinct values of $R(k)$, making it more likely to find the maximum there. The following toy example illustrates this mechanism.

Let $x_1, ..., x_5$ be i.i.d. continuous random variables and consider the sequence $x_1, x_2, x_3, ..., x_3, x_4, x_5$ in which $x_3$ is repeated 100 times. Each of the five variables is equally likely to be the largest, so the maximum over the sequence is at one of the four end positions with probability $4/5$, although the block of copies holds 100 of the 104 positions. The middle of $\{R(k) : 1 \leq k \leq n-1\}$ plays the role of the block of copies, and the ends that of the distinct variables.

To formalize this intuition, the paper links the correlation structure of $\{R(k) : 1 \leq k \leq n-1\}$ with the distribution of the maximizer $\hat{k}$ by introducing the *relative imbalance* of a division, $v_k := \log(k/(n-k))/\log(n-1)$. Larger absolute values of $v_k$ correspond to divisions that are more imbalanced, that is, leave many more observations in one subsample than in the other. Precisely, $v_k$ equals $-1$ for the maximally imbalanced division with one observation on the left, increases to $0$ for the perfectly balanced division ($\frac{n}{2}$ observations in each), and to $1$ for the other maximally imbalanced division with one observation on the right. The correlation between two values $R(k)$ and $R(j)$ depends negatively on $|v_k - v_j|$: those that are further from each other in relative imbalance are less correlated (Proposition 3). The maximizer $\hat{k}$, in turn, is asymptotically uniformly distributed in relative imbalance under the null, that is, $v_{\hat{k}} \xrightarrow{d} \text{Uniform}\,[-1, 1]$ (Theorem 1). Therefore, the intervals of $1 \leq k \leq n-1$ that are wider in relative imbalance produce values of $R(k)$ that are less correlated and are also more likely to host the maximizer, as the uniform distribution dictates. The analysis of the mapping $k \mapsto v_k$ demonstrates that the end regions of $[1, n-1]$ span a much wider share of the relative imbalance scale $[-1, 1]$ than the middle. Thus, the ends contain more uncorrelated values of $R$ and are more likely to host the maximizer.

The second part of the results is a correction that removes the end-cut preference and makes the distribution of the maximizer approximately asymptotically uniform. Proposition 5 shows that regions wider in relative imbalance give the maximum of $R^2(k)$ over them an *additive boost* proportional to the logarithm of their width. The paper hence proposes to penalize the contrast statistics $R^2(k)$ at unbalanced divisions additively, with a penalty increasing with the imbalance, which offsets the boost that the end regions give and thus levels the distribution of the maximizer. The exact leveling penalty that makes the distribution of the maximizer asymptotically uniform under the null has no closed form. The paper proposes a simple approximation derived to match the growth rate of the leveling penalty. This simple approximate penalty closely matches the numerically found leveling penalty. As a result, the distribution of the maximizer of the penalized criterion is very close to uniform, which is shown in simulations. Correcting the end-cut preference in this way simultaneously corrects the divergence of the maximum.

The penalized maximum $\max_{1 \leq k \leq n-1} R_{\text{pen}}(k)$ has a nondegenerate limiting distribution under the null (Proposition 7), which makes testing with fixed critical values possible. Unlike trimming, a popular remedy in the literature, the penalized criterion admits every $k$, so breaks anywhere in the sample can be detected, not only inside a trimmed region that is chosen somewhat arbitrarily.[1] The proposed test has good power wherever the break lies, because the distribution of the penalized maximizer does not favor any part of the sample. Each competing test from the previous literature favors some part: the untrimmed test, which subtracts the diverging centering term, favors the ends, and the trimmed test the region between the trimming points. The multiplicative weights of Baek (2024) overpenalize the ends, so that test favors the middle. These tests have high power against breaks in the part they favor and lower power elsewhere. In simulations, the power of the penalized test is close to that of the most powerful of them at every break date, so it better suits an agnostic researcher with no prior reason to expect the break in a particular part of the sample.

[1] For researchers who still prefer trimming, the results help quantify its benefit: excluding the ends of the sample lowers the critical value by an amount determined by the share of the relative imbalance scale that the excluded divisions occupy (Proposition 5). This gain can then be weighed against the loss of power against breaks in the excluded regions, and the comparison can guide a more principled choice of the trimming fraction than the currently prevalent rule of thumb $\alpha = 0.15$.

Using the penalized statistic to construct trees restores the polynomial rates of uniform convergence of trees in the setting studied by Cattaneo, Klusowski, and Yu (2025) by removing what slows them down: the extremely small nodes produced by the end-cut preference. The method is simple to implement and does not require tuning parameters.

The paper is organized as follows. Section 2 presents the two settings in which the statistic is used, structural break testing and the CART algorithm, and shows their connection. Section 3 presents the main results on the mechanism behind the end-cut preference, which lead to the additive penalty introduced in Section 4, where the properties of the penalized statistics are established. Section 5 applies the penalized statistic to trees. Section 6 illustrates the performance of the penalized maximum and maximizer in break testing and in regression trees.

## 2. THE STATISTIC IN TWO SETTINGS: STRUCTURAL BREAKS AND TREES

The theory of Section 3 and Section 4 is developed for $\hat{R}$ and $\hat{k}$ computed from an arbitrary sample $y_{(1)}, ..., y_{(n)}$ listed in some given ordering. The practical usefulness of these results comes from the use of these statistics in the two applications below. The first is change point detection, illustrated here by the simplest model, a break in the mean.

EXAMPLE 1: *Break in the mean.*

$$y_i = \mu + \delta \, 1\{i > k_0\} + u_i, \quad i = 1, ..., n,$$

where $x_i = i$, so that $y_{(i)} = y_i$, the errors $u_i$ are i.i.d. with mean zero, and the break date $k_0 \in \{1, ..., n-1\}$ is unknown. The null hypothesis of no change (no break) is $\delta = 0$. For each $k$, $R^2(k)$ is the Lagrange multiplier statistic for testing $\delta = 0$ when $k_0 = k$, and $\hat{k}$ minimizes the sum of squared residuals from the least-squares fit of the model.

The analysis of this paper can be extended to more complicated change point models, where the sup-LM statistic (Andrews (1993)) and the least-squares estimator of the break date (Bai (1994)) are also functions of cumulative sums.

The same statistics arise implicitly in CART. A tree recursively partitions the covariate space into rectangles and predicts the outcome at a new point by the mean outcome in the rectangle that contains it. Random forests (Breiman (2001)), a widely used prediction method, average the predictions of many such trees.

Example 2: *CART algorithm.* Let $y_i$ be an outcome and $x_i \in \mathbb{R}^d$ a vector of covariates. The root node of the tree is the whole sample. At each step, the algorithm splits a node into the two child nodes $\{i : x_{ij} \leq \tau\}$ and $\{i : x_{ij} > \tau\}$ along the covariate $j$ and threshold $\tau$ that maximize the impurity reduction defined below, and repeats this step in each child node until a stopping criterion is met. The nodes that are not split further are called *leaves*, and the tree predicts by the mean outcome in each leaf. Within a node holding $n$ observations, let $y_{(1)}, ..., y_{(n)}$ be the outcomes listed in increasing order of $x_{ij}$, assumed distinct, so that every threshold between the $k$-th and $(k + 1)$-th smallest values of $x_{ij}$ produces the $k$-th division. Breiman et al. (1984) defined the *impurity reduction* of the split as

$$\Delta(\tau; j) := \frac{1}{n} \left( \sum_{i=1}^{n} (y_i - \bar{y})^2 - \sum_{i: x_{ij} \leq \tau} (y_i - \bar{y}_L)^2 - \sum_{i: x_{ij} > \tau} (y_i - \bar{y}_R)^2 \right), \tag{4}$$

where $\bar{y}$ is the mean outcome in the node and $\bar{y}_L, \bar{y}_R$ are the mean outcomes in the two child nodes.

Maximizing $|R(k)|$ in place of the impurity reduction produces exactly the same tree, because the tree and its predictions are determined by the sequence of splits and the two criteria have the same maximizer:

Proposition 1 *For every $j$ and $\tau$, let $R(\tau; j)$ be computed as in (1) with the left and right subsamples $\{i : x_{ij} \leq \tau\}$ and $\{i : x_{ij} > \tau\}$. Then $\Delta(\tau; j)$ is a strictly monotone transformation of $R^2(\tau; j)$, so the covariate and threshold that maximize $\Delta$ maximize $|R|$.*

The result of Proposition 1 is intuitive: the motivation for the CART approach is to detect regions of the covariate space where the distribution of the outcome (more precisely, its mean) differs, and then to use only local information to form predictions. The structural break problem, in turn, aims at explicitly testing for such changes in the distribution.

Both applications depend on the behavior of $\hat{R}$ and $\hat{k}$ under the null of no change. A valid break test requires the null distribution of $\hat{R}$, but $\hat{R}$ diverges under the null (Andrews (1993)) and therefore cannot be used with fixed critical values. The maximizer $\hat{k}$ converges to the ends of the sample under the null, the phenomenon termed end-cut preference by Breiman et al. (1984); in trees, where the null holds when the covariate carries no signal, this produces splits that leave very few observations in one child node. Section 3 explains the mechanism behind both properties.

## 3. THE MAXIMUM AND THE MAXIMIZER UNDER THE NULL

The null hypothesis is that $y_{(1)}, ..., y_{(n)}$ are i.i.d. with variance $\sigma^2 \in (0, \infty)$, and it is maintained throughout this section. In Example 1 this is $\delta = 0$. For CART it holds at the root node when the pairs $(x_i, y_i)$ are i.i.d. and $y_i$ is independent of $x_{ij}$, since the ordering is then a function of the covariates alone. Two properties of $\hat{R}$ and $\hat{k}$ are known.

PROPOSITION 2 — Andrews (1993); Breiman et al. (1984): *Under the null, as* $n \to \infty$,

*(i)* $\max_{1 \leq k \leq n-1} |R(k)| \xrightarrow{p} \infty$;

*(ii)* $P\left(\alpha \leq \hat{k}/n \leq 1 - \alpha\right) \to 0$ *for every* $\alpha \in (0, 1/2)$.

Part (ii) means that, when there is no change in the mean, $\hat{k}/n$ converges in probability to the ends of the sample. The rest of the section explains this behavior in two steps. First, a change of scale from $k$ to the relative imbalance $v_k$, tied to the correlation structure of $R(k)$, yields a nondegenerate joint limit of the maximum and the maximizer (Theorem 1). Second, the analysis of the map $k \mapsto v_k$ shows how part (ii) emerges and suggests the correction developed in Section 4.

DEFINITION 1: *Relative imbalance.*

$$v_k := \frac{\log(k/(n-k))}{T_n}, \tag{5}$$

with $T_n := \log(n-1)$, is called the *relative imbalance* of the $k$-th division of the sample.

The relative imbalance increases from $v_1 = -1$ to $v_{n-1} = 1$, with $v_k = 0$ at the balanced division that leaves $n/2$ observations on each side. Write $v_{\hat{k}}$ for the relative imbalance of the maximizer $\hat{k}$.

THEOREM 1 *Let $\mathbb{E}|y|^\nu < \infty$ for some $\nu > 2$. As $n \to \infty$,*

$$\left( \max_{1 \le k \le n-1} R^2(k) - b(T_n), v_{\hat{k}} \right) \xrightarrow{d} (G, V),$$

*where $G$ has the Gumbel distribution with scale two,*

$$P(G \le x) = \exp\left(-2e^{-x/2}\right), \qquad x \in \mathbb{R}, \tag{6}$$

*$V$ is uniform on $[-1, 1]$ and independent of $G$, and*

$$b(T) := 2 \log T + \log \log T - \log \pi, \quad T > e. \tag{7}$$

The limit of the maximum is known (Yao and Davis (1986), Csörgő and Horváth (1997)). The limit of the maximizer, its independence of the maximum, and the joint convergence are new. The joint law is necessary for the correction in Section 4, since the correction modifies the maximum and the maximizer together.

Since the maximizer is uniform in relative imbalance, an interval of divisions hosts $\hat{k}$ with probability proportional to its width in relative imbalance. The same width determines the correlation between the statistics at the endpoints of the interval:

PROPOSITION 3 — Correlation structure: *For every $n$, the statistic $\hat{\sigma}R(k)$ has the same variance at every division, and its correlation at two divisions depends on the divisions only through their distance in relative imbalance: for $1 \leq j \leq k \leq n-1$,*

$$\mathrm{Var}(\hat{\sigma}R(k)) = \sigma^2, \qquad \mathrm{corr}(\hat{\sigma}R(j), \hat{\sigma}R(k)) = (n-1)^{-(v_k - v_j)/2}.$$

Consecutive divisions turn out far apart in relative imbalance near the ends of the sample and close together near the middle (Figure 1, panel (a)). By Proposition 3, the statistics at consecutive divisions are therefore markedly less correlated near the ends and almost perfectly correlated near the middle (panel (b)). Qualitatively, such behavior of the correlation is expected: $R(k)$ and $R(k+1)$ differ by moving one observation from the left to the right subsample, and such a move is likely to change the statistic by much when either subsample is small, that is, near the ends, and unlikely to do so when both are large.

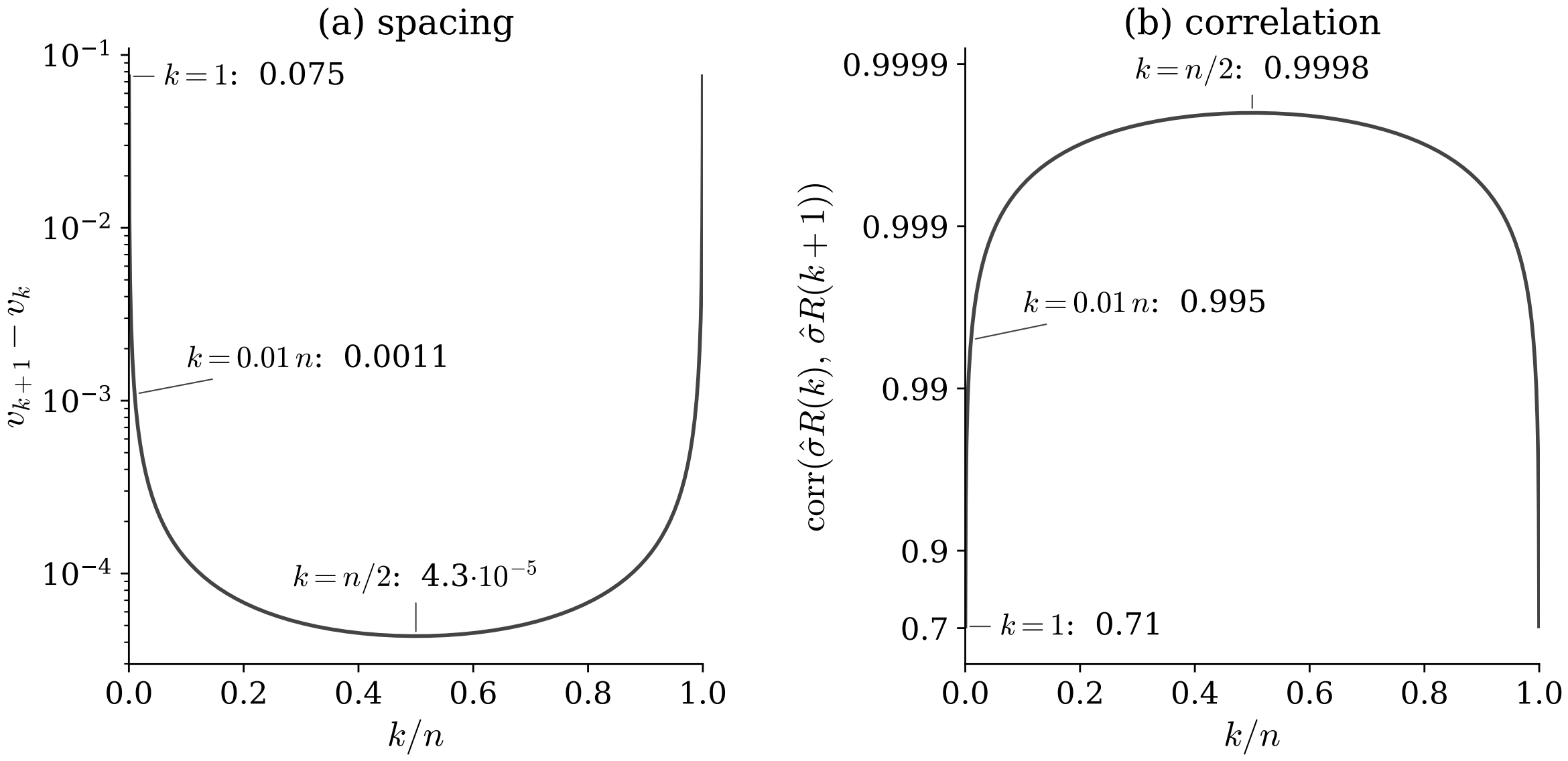

Figure 1: Consecutive divisions at $n = 10^4$. Panel (a): the spacing $v_{k+1} - v_k$ in relative imbalance, logarithmic scale. Panel (b): the correlation of $\hat{\sigma}R(k)$ and $\hat{\sigma}R(k+1)$ by Proposition 3.

Figure 2 illustrates the mapping $k \mapsto v_k$ at $n = 10^4$: intervals that host the maximizer with equal probability have very unequal widths on the scale $k/n$. For example, the outermost one percent of the sample at the two ends together hosts $\hat{k}$ with probability tending to $1/2$, while the central 82 percent hosts it with probability tending to $1/4$. The figure maps eight intervals $B_1, ..., B_8$ of equal width $1/4$ in relative imbalance (bottom) to the scale $k/n$ (top), and by Theorem 1 each hosts $\hat{k}$ with probability tending to $1/8$. The end intervals $B_1, B_2$ and $B_7, B_8$ lie outside the dotted lines at $k/n = 0.01$ and $0.99$, and the central intervals $B_4, B_5$ span $[0.09, 0.91]$.

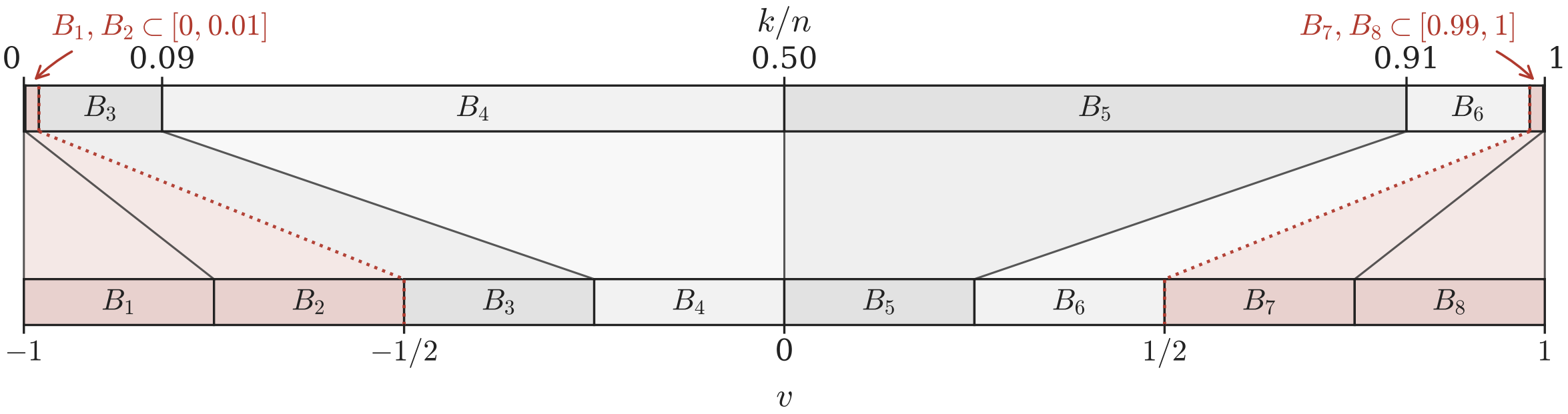

Figure 2: Eight intervals $B_1, ..., B_8$ of equal width $1/4$ in relative imbalance at $n = 10^4$, on the scale $v$ (bottom) and on the scale $k/n$ (top). The dotted lines mark $\min(k, n - k) = n^{1/2}$ ($k/n = 0.01$ and $0.99$, $v = \pm 1/2$).

The following result formalizes the mapping between the two scales.

PROPOSITION 4 *For every sequence $\alpha_n \in (0, 1/2]$, the divisions with $\alpha_n \leq k/n \leq 1 - \alpha_n$ are exactly those with $|v_k| \leq \gamma_n(\alpha_n)$, where $\gamma_n(\alpha_n) := \log((1 - \alpha_n)/\alpha_n)/T_n$, and*

*(i) $\gamma_n(\alpha_n) \to 0$ if and only if $\log(1/\alpha_n) = o(\log n)$; in particular, this holds for every fixed $\alpha_n = \alpha \in (0, 1/2]$.*

*(ii) $\gamma_n(\alpha_n) \to 1 - c$ if $\alpha_n = n^{c-1}$ with $c \in (0, 1)$.*

Combined with Theorem 1, this gives the law of the maximizer in the original coordinates. Let $\hat{m} := \min\left(\hat{k}, n - \hat{k}\right)$ be the number of observations in the smaller subsample induced by $\hat{k}$.

COROLLARY 1 *Under the conditions of Theorem 1,*

$$\sup_{1 \leq m \leq n/2} \left| P(\hat{m} \leq m) - \frac{\log m}{\log n} \right| \to 0.$$

*In particular, $P(\hat{m} \leq n^c) \to c$ for every $c \in [0, 1]$.*

That is, $\log \hat{m} / \log n$ is asymptotically uniform on $[0, 1]$, so the smaller subsample holds at most $n^{1/2}$ observations with probability tending to $1/2$, as the end intervals in Figure 2 illustrate. In trees, $\hat{m}$ is the size of the smaller child node when the covariate carries no signal; in this context, the limit $P(\hat{m} \leq n^c) \to c$ was conjectured by Cattaneo, Klusowski, and Tian (2022) (Remark 1).

Correcting the end-cut preference requires knowing how large the advantage of the end regions is, that is, how the distribution of the maximum of $R^2(k)$ over a region depends on the region. The next result gives this distribution in the limit.

PROPOSITION 5 — Competition among imbalance bins: *Let $-1 \leq a_1 < b_1 \leq a_2 < b_2 \leq \cdots \leq a_m < b_m \leq 1$. For each $j$ let $A_j := \{k : a_j \leq v_k \leq b_j\}$ be the divisions with relative imbalance in $[a_j, b_j]$, $p_j := (b_j - a_j)/2$ the share of $[-1, 1]$ they cover, and $\mathcal{M}_j := \max_{k \in A_j} R^2(k)$ the maximum over the bin. If $\mathbb{E}|y|^\nu < \infty$ for some $\nu > 2$, then as $n \to \infty$:*

*(i) for every $j$, $P(\arg\max_i \mathcal{M}_i = j) \to p_j/(p_1 + \ldots + p_m)$;*

*(ii) $(\mathcal{M}_1 - b(T_n), \ldots, \mathcal{M}_m - b(T_n)) \xrightarrow{d} (G_1 + 2 \log p_1, \ldots, G_m + 2 \log p_m)$, where $G_1, \ldots, G_m$ are independent copies of the Gumbel random variable $G$ in (6).*

When the bins cover all divisions ($a_1 = -1$, $b_j = a_{j+1}$, $b_m = 1$), $\max_j \mathcal{M}_j = \max_k R^2(k)$ and $\arg\max_j \mathcal{M}_j$ is the bin containing $\hat{k}$. Then, by part (i) of Proposition 5, a bin covering a share $p$ of the relative imbalance scale hosts the maximizer with probability tending to $p$, and by part (ii), the maximum over it, centered by $b(T_n)$, has the limit distribution $P(G \leq x)^p$: by (6),

$$P(G + 2 \log p \leq x) = \exp\left(-2pe^{-x/2}\right) = P(G \leq x)^p, \qquad x \in \mathbb{R}.$$

Intuitively, the result above can be understood through the lens of the toy example from the introduction. In this example, $x_1, ..., x_5$ are i.i.d. continuous random variables, and the sequence $x_1, x_2, x_3, ..., x_3, x_4, x_5$ is considered, in which $x_3$ is repeated 100 times. Any set of consecutive positions in the sequence that contains $r$ of the five independent variables hosts the maximum with probability $r/5$, and the maximum over it has distribution function $F^r = \left(F^5\right)^{r/5}$, where $F$ is the common distribution function of $x_1, ..., x_5$ and $F^5$ is that of the maximum over the whole sequence. So $p$, the share of the relative imbalance scale that a region spans, plays the same role as $r/5$, the share of the independent variables contained in the set.

Proposition 5 also has a discrete choice interpretation. The limit $G_j + 2 \log p_j$ in part (ii) has the form of the utility of alternative $j$ in the multinomial logit model of McFadden (1974), with the systematic part $2 \log p_j$ and independent Gumbel shocks $G_j$, and the bin that hosts the maximizer is the chosen alternative. Part (i) is then the logit formula for the choice probabilities. So the bins corresponding to the end regions have a larger systematic utility part and are therefore selected more often. This connection also suggests the recipe for a penalty that levels the distribution of the maximizer: the penalty should subtract the systematic part of the bins. The next section provides details.

# 4. PENALIZED STATISTIC

## 4.1. LEVELING PENALTY AND ITS APPROXIMATION

Let

$$L_k := \log\left(\frac{n^2}{4k(n-k)}\right), \tag{8}$$

which is zero at $k = n/2$ and increases toward the ends. Up to a constant, $2L_k$ is the additive shift that, by Proposition 5, the maximum of $R^2(k)$ receives over an interval of a given length around a division $k$ near the ends, as explained after Figure 3. $L_k$ will be a building block of an additive penalty proposed in this section, which makes the resulting maximizer approximately asymptotically uniform. An approximation is needed because the penalty that makes the maximizer asymptotically uniform, called the *leveling penalty*, has no closed form.

Definition 2: *Leveling penalty.* A continuous increasing function $\psi : [0, \infty) \to [0, \infty)$ with $\psi(0) = 0$ is *leveling* if, under the null, the maximizer $\hat{k}_\psi$ of $R^2(k) - \psi(L_k)$ over $1 \leq k \leq n - 1$ has an asymptotically uniform distribution, that is, satisfies

$$\sup_{0<x<1} \left| P\left(\hat{k}_\psi \leq xn\right) - x \right| \to 0. \tag{9}$$

A leveling penalty can be found from a limit problem. On the scale $u_k := \log(k/(n - k)) = T_n v_k$, the statistics $R(k)$ can be asymptotically approximated by a stationary Gaussian process $U(u)$ (Lemma 1 in Appendix A), and $L_k = L(u_k)$. Since $k/n = e^{u_k}/(1 + e^{u_k})$, a uniform limit on the scale $k/n$ is a standard logistic limit on the scale $u$, and the limit problem is to find $\psi$ such that

$$u^* := \arg\max_{u \in \mathbb{R}} \left(U(u)^2 - \psi(L(u))\right) \text{ has the standard logistic distribution.} \tag{10}$$

Proposition 6 — Leveling in the limit: *Let $\mathbb{E}|y|^\nu < \infty$ for some $\nu > 2$, and let $\psi : [0, \infty) \to [0, \infty)$ be continuous and increasing with $\psi(0) = 0$ and $\inf_{L \geq 0}(\psi(L) - 2L) > -\infty$. If the maximizer $u^*$ in (10) is almost surely unique and has the standard logistic distribution, then $\psi$ is leveling, so (9) holds.*

However, (10) has no closed-form solution. The paper approximates the solution by $2L_k - L_k/(L_k + 1)$, which leads to the penalized CUSUM statistics:

Definition 3: *Penalized CUSUM.*

$$R_{\text{pen}}(k) := R^2(k) - 2L_k + \frac{L_k}{L_k + 1}, \qquad 1 \leq k \leq n - 1,$$

and $\hat{k}_{\text{pen}}$ is a maximizer of $R_{\text{pen}}(k)$ over $1 \leq k \leq n - 1$.

The penalty of Definition 3 satisfies the growth condition in Proposition 6.

Figure 3 shows the numerically found exact leveling penalty $\psi^*$ together with the approximate penalty of Definition 3. The numerical algorithm to compute $\psi^*$ is inspired by the algorithm of Berry, Levinsohn, and Pakes (1995) because of the connection of Proposition 5 with the discrete choice model mentioned above (see Appendix B for details). The two penalties nearly coincide in the interior and differ noticeably only near the ends, over a small share of the divisions, so the maximizer of $R_{\text{pen}}$ is close to uniform, as the simulations in Section 6 demonstrate.

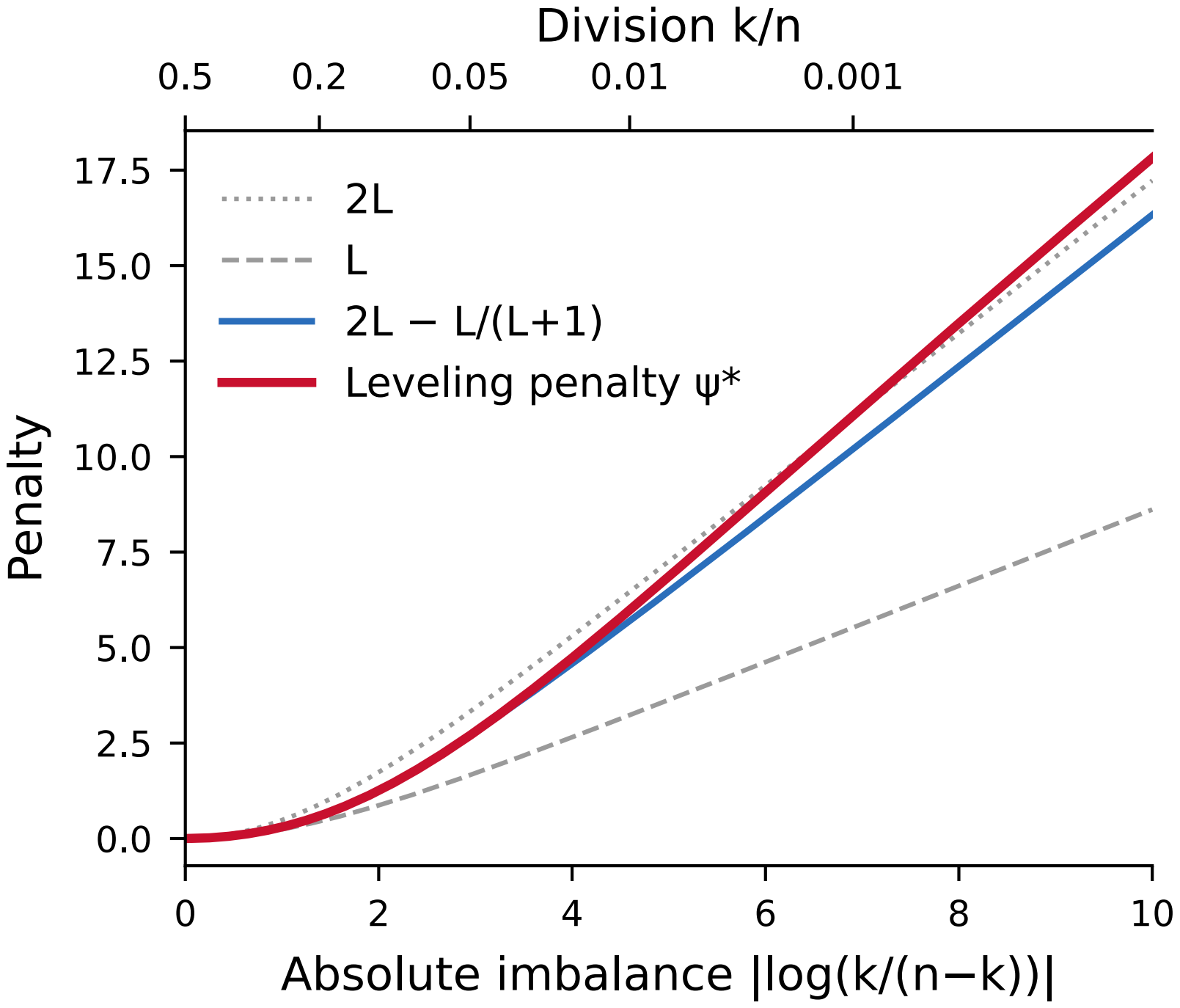

Figure 3: The leveling penalty $\psi^*$ computed from (10) and the penalty of Definition 3, against the absolute imbalance $|\log(k/(n-k))|$; the top axis gives the division $k/n$. The reference lines are $2L$, the growth toward the ends, and $L$.

To better understand the approximate penalty in Definition 3, note that, as Figure 3 demonstrates, the leveling penalty grows like $2L$ toward the ends (large imbalance) and more slowly near the balanced division. The rate $2L$ near the ends comes from Proposition 5. It offsets the additive shift that, by Proposition 5, the maximum of $R^2(k)$ receives over intervals near the ends. To see that, let $v_k'$ be the derivative of $v_k$ with respect to $k$,

$$v_k' = \frac{n}{T_n k(n-k)}.$$

Then the length of an interval of $dk$ divisions in relative imbalance equals $v'_k\,dk$, which spans the share $p = (v'_k\,dk)/2$ of the relative imbalance interval $[-1, 1]$ of length 2. By Proposition 5 the maximum of $R^2(k)$ over such an interval is shifted by

$$2\log p = 2\log\left(\frac{dk}{2}\frac{n}{T_n k(n-k)}\right) = 2L_k + C,$$

where $C$ does not depend on $k$. Subtracting $2L_k$, therefore, removes this shift, so near the ends, intervals of equal length $dk$ host the maximizer of $R^2(k) - 2L_k$ with equal probability. This explains the rate $2L_k$ at which the penalty grows near the ends.

The argument of Proposition 5, however, does not reach the interior, which explains why the leveling penalty behaves differently from $2L$ near the balanced division. The reason is that Proposition 5 concerns intervals whose width in relative imbalance stays bounded away from zero, while every fixed interior interval $[\alpha n, (1-\alpha)n]$ has vanishing width (Proposition 4). In the interior, the values of $R(k)$ at neighboring divisions are strongly correlated (Proposition 3), and which of them is largest is decided by the increments of one correlated sequence, not by maxima over nearly independent regions. The approximate penalty in Definition 3 is thus designed to grow like $2L$ toward the ends and more slowly in the interior.

## 4.2. PROPERTIES OF PENALIZED CUSUM

The penalized criterion has a nondegenerate limiting distribution under the null. This makes testing with fixed critical values possible.

PROPOSITION 7 — Bounded maximum: *Let* $\mathbb{E}|y|^\nu < \infty$ *for some* $\nu > 2$*, let* $U$ *be the process of (10) and* $L(u) := 2\log\cosh(u/2)$*. Then*

$$Q := \sup_{u\in\mathbb{R}}\left(U(u)^2 - 2L(u) + \frac{L(u)}{L(u)+1}\right)$$

*is almost surely finite, and* $\max_{1\le k\le n-1} R_{\text{pen}}(k) \xrightarrow{d} Q$ *as* $n \to \infty$*.*

Critical values for a test that rejects the null for large $\max_k R_{\text{pen}}(k)$ are therefore quantiles of $Q$, which involves no unknown quantity. In practice the supremum over $\mathbb{R}$ is not computed. Two alternatives are available. The first is to simulate $\max_k R_{\text{pen}}(k)$ at the sample size at hand with independent standard normal outcomes, a maximum over $n - 1$ divisions whose distribution converges to that of $Q$ by Proposition 7. The second is to use the permutation distribution of $\max_k R_{\text{pen}}(k)$ obtained by permuting the outcomes across positions, which under the null has exact level for every error distribution (Antoch and Hušková (2001) apply the permutation principle to change-point tests). Formal results on the permutation distribution of the penalized statistic are beyond the scope of this paper and left for future research.

Turning to the maximizer, the penalty keeps it in the interior of the sample, in contrast to part (ii) of Proposition 2. Let $\hat{m}_{\text{pen}} := \min\left(\hat{k}_{\text{pen}}, n - \hat{k}_{\text{pen}}\right)$ be the number of observations in the smaller subsample of the division $\hat{k}_{\text{pen}}$.

Proposition 8 — Interior maximizer: *Under the conditions of Proposition 7,*

$$\lim_{\alpha \to 0} \liminf_{n \to \infty} P\left(\alpha \leq \hat{k}_{\text{pen}}/n \leq 1 - \alpha\right) = 1.$$

*In particular,* $P\left(\hat{m}_{\text{pen}} \leq n^c\right) \to 0$ *for every* $c \in (0, 1)$.

For the unpenalized maximizer the same probability tends to $c$ (Corollary 1). The next section shows what this difference means for trees.

## 5. Penalized Trees

Penalized CART, which splits each node at the maximizer of the penalized CUSUM, restores the polynomial rates of uniform convergence of the tree estimator that are lost under CART. The estimator is the average outcome in a leaf, so its accuracy depends on the number of observations in the leaf. When a covariate carries no signal, the end-cut preference of CART produces polynomially small child nodes with probability bounded away from zero (Corollary 1). The averages in such nodes are inaccurate, and the uniform convergence of the estimator is therefore slower than any polynomial rate (Cattaneo, Klusowski, and Yu (2025)). The penalized criterion removes the end-cut preference and hence the small nodes (Proposition 8), which restores the polynomial rates, as the next result shows.

Consider the following simple setting. It is a special case of the one in Section SA-2 of the supplement of Cattaneo, Klusowski, and Yu (2025), with a single covariate, and suffices to demonstrate the failure of CART emphasized there as well as its correction by the penalty. The statistic is computed within each node, and at depth $K \geq 2$ the result is stated for the penalty of Definition 3 multiplied by $1 + \eta$:

$$R^{\eta}_{\text{pen}}(k) := R^2(k) - (1 + \eta)\left(2L_k - \frac{L_k}{L_k + 1}\right), \qquad 1 \leq k \leq n - 1,$$

so that $R^0_{\text{pen}} = R_{\text{pen}}$. The factor $1 + \eta$ is needed only in the proof, at depth $K \geq 2$, where any fixed $\eta > 0$ suffices. The simulations use $\eta = 0.05$, and the results with $\eta = 0$ are nearly the same.

Assumption 1:

(i) $(x_i, y_i)$, $i = 1, \ldots, n$, are i.i.d.; $x_i \in \mathbb{R}$ is continuously distributed and independent of $y_i$.

(ii) $\sigma^2 := \operatorname{Var}(y) \in (0, \infty)$ and $\mathbb{E} \exp(\lambda(y - \mu)/\sigma) \leq \exp(\lambda^2/2)$ for all $\lambda \in \mathbb{R}$, where $\mu := \mathbb{E}y$.

(iii) A tree of depth $K = K_n \geq 1$, possibly depending on $n$, is grown on the whole sample by applying a splitting rule recursively within each node. The tree predicts by the leaf means. CART maximizes $R^2$ in each node; penalized CART maximizes $R^{\eta}_{\text{pen}}$ in each node, with $\eta \geq 0$ fixed.

A leaf $I \subseteq \{1, \ldots, n\}$ is the set of observations it contains, with $n_I := |I|$ and $\bar{y}_I := n_I^{-1} \sum_{i \in I} y_i$. Let

$$\hat{m}_K := \min_I n_I, \qquad \text{err}_K := \max_I |\bar{y}_I - \mu|,$$

the minimum and the maximum over the leaves $I$ of the tree: the smallest leaf size and the sup-norm error of the tree.

Proposition 9 — Polynomial rates: *Suppose Assumption 1 holds and fix* $c \in (0, 1/2)$.

*(i)* CART: $\liminf_{n \to \infty} P(\hat{m}_K \leq n^{2c}) \geq 2c$ *and* $\liminf_{n \to \infty} P(\text{err}_K \geq n^{-c}) \geq 2c$.

*(ii)* Penalized CART: *if* $K = 1$, *or if* $\eta > 0$ *and* $(4(1 + \eta)/\eta)^K = o(\log n)$, *then* $P(\hat{m}_K \leq n^{2c}) \to 0$ *and* $P(\text{err}_K \geq n^{-c}) \to 0$.

Part (i) corresponds to Theorems SA-1 and SA-3 in the supplement of Cattaneo, Klusowski, and Yu (2025). It holds for every depth $K_n \geq 1$, because no later split enlarges the small child node of the root split. Part (ii) shows that the penalty restores every rate $n^{-c}$, $c < 1/2$, for every fixed $K$ and for $K_n \to \infty$ slowly enough; for fixed $K$ the condition holds for every $\eta > 0$.

## 6. SIMULATIONS

The penalized criterion is applied in two settings: break tests and CART. Under the null, the penalized maximizer is close to uniform, while the maximizers for the three other criteria concentrate at the ends, at the trimming points and in the middle of the sample (Figure 4). Thus, each of the three other tests favors some part of the sample when looking for a break and has high power against breaks inside the region it favors and lower power outside it. The test based on the penalized criterion does not favor any region and shows good power across the entire range of potential break dates, with only a slight loss in the regions where one of the other tests dominates (Figure 5, Figure 6). In regression trees, the penalty removes the small leaves of CART and restores the rate $n^{-1/2}$ at depth one (Figure 7, Figure 8).

### 6.1. BREAK TESTS

The design is

$$y_i = \delta\, 1\{i > k_0\} + u_i, \quad u_i \sim \mathcal{N}(0, 1), \quad i = 1, ..., n,$$

for some $1 \leq k_0 \leq n - 1$, and $\delta = 0$ under the null.

The distribution of the maximizer $\hat{k}$ is studied under the null and under a single break. For the single break alternative, $k_0 = 0.15\, n$ and $\delta = \frac{6}{\sqrt{n}}$. The break size is of order $1/\sqrt{n}$, as under the local alternatives of Andrews (1993): the mean of $R(k_0)$ is then the same at every $n$ and smaller in absolute value than the $5\%$ critical values of the tests, so the break is neither detected nor dated with certainty at any $n$. In the power comparisons, each test rejects the null when its maximized statistic exceeds its $95\%$ null quantile, so the tests have exact size $0.05$.

Four estimators are compared:

- $\arg\max_{1 \leq k \leq n-1} R^2(k)$: the untrimmed maximizer.

- $\arg\max_{0.15n \leq k \leq 0.85n} R^2(k)$: the 15%-trimmed CUSUM maximizer of Andrews (1993), shown under the null only.
- $\arg\max_k R_{\text{pen}}(k)$: the penalized maximizer proposed in this paper.
- $\arg\max_k \sqrt{k(n-k)}|R(k)|$: the maximizer of Baek (2024).

Baek (2024) proposes the weighted maximizer

$$\hat{k}_\omega := \arg\max_{1 \leq k \leq n-1} \omega_k |R(k)|, \qquad \omega_k := \left(\frac{k(n-k)}{n^2}\right)^\gamma, \quad \gamma \geq 0,$$

with $\gamma = 1/2$; $\gamma = 0$ gives $\hat{k}$. Such weights decrease toward the ends of the sample and so counteract the end-cut preference. However, they overpenalize the ends. Because the weight multiplies the signal of a break together with the noise, this bias toward the middle does not vanish as the break grows, and it costs power against breaks near the ends; Figure 4 and Figure 5 show both.

Only the penalized maximizer is close to uniform under the null (Figure 4, panel (a)). The untrimmed maximizer concentrates at the ends of the sample and the maximizer of Baek (2024) in the middle; trimming to $[0.15n, 0.85n]$ does not remove the end-cut preference but moves it to the trimming points. Under a break, each maximizer keeps its null shape around the peak at $k_0$ (panel (b)): the untrimmed maximizer keeps its spikes at both ends, the maximizer of Baek (2024) shifts its mass toward the middle of the sample, and the penalized maximizer has neither the spikes nor the shift. The trimmed maximizer is omitted from panel (b) because the break at $k_0 = 0.15n$ lies on the boundary of the trimmed set.

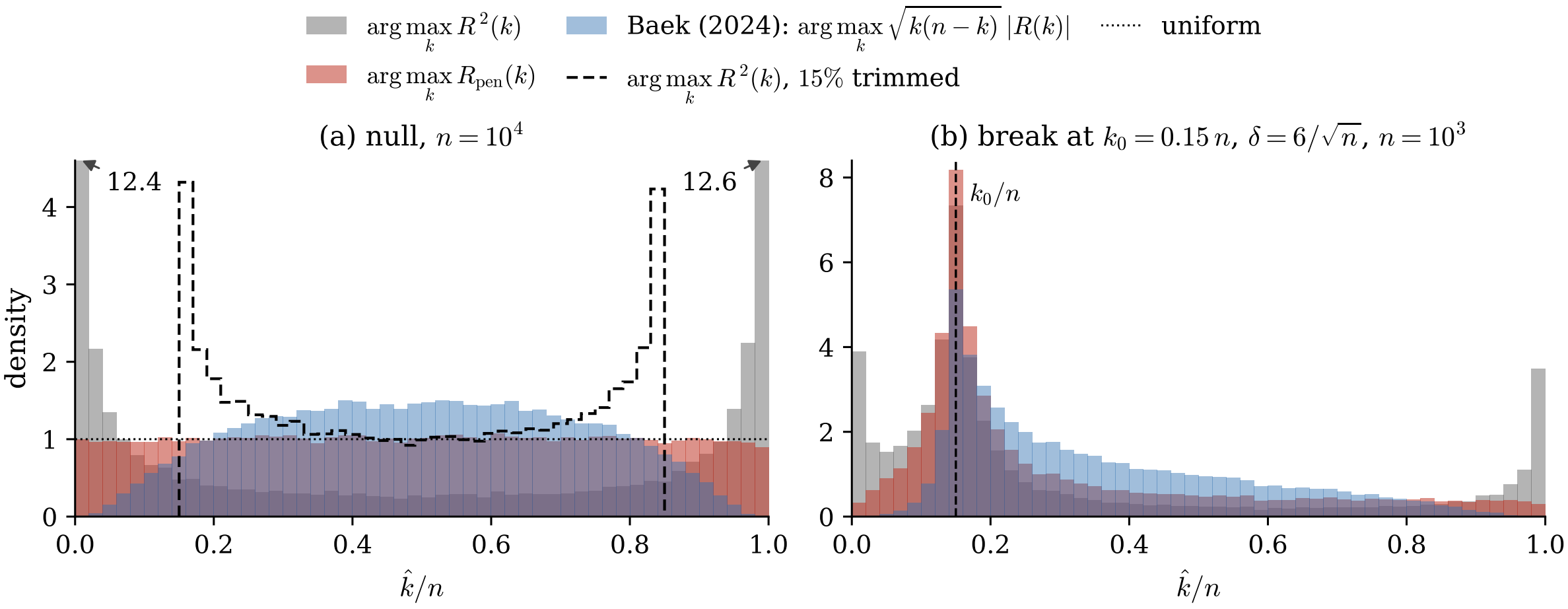

Figure 4: Density of the selected division $\hat{k}/n$ for the four maximizers; bins of width $0.02$, 40,000 replications. Dotted: the uniform density; the two end bins of $\arg\max R^2$ in panel (a) are clipped, with heights $12.4$ and $12.6$.

Near-uniformity under the null is not specific to normal errors. Appendix C repeats the simulation with skewed, heavy-tailed and discrete errors: the penalized maximizer remains close to uniform in the interior of the sample for all of them, while heavy-tailed and skewed errors leave some excess at the extreme ends.

Turning to the local power of the tests, the penalized test is close to the most powerful of the four tests at every break date (Figure 5, panel (a)), and the penalized estimator dates the break without a systematic direction of error (panel (b)).

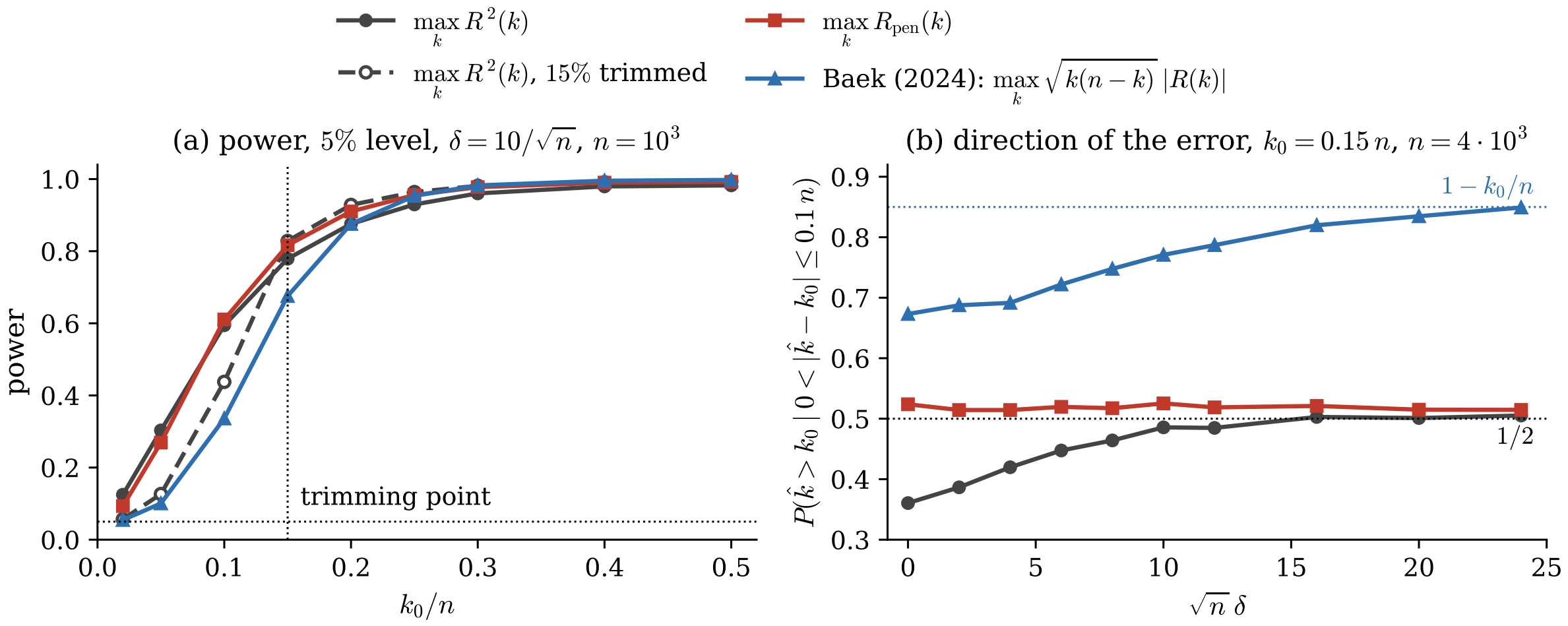

Figure 5: (a) Power of the $5\%$ tests of no break against a single break at $k_0$; $n = 1000$, $\delta = 10/\sqrt{n}$, 10,000 replications per point, critical values from 25,000 null replications. (b) $P\left(\hat{k} > k_0 \mid 0 < \left|\hat{k} - k_0\right| \le 0.1n\right)$ against $\sqrt{n}\delta$; 12,000 replications per point; dotted lines at $1/2$ and at $1 - k_0/n = 0.85$.

The trimmed test and the test of Baek (2024) lose much of their power against breaks near the ends, where the penalized and untrimmed tests keep it. Inside the trimmed set the penalized test is close to the trimmed test and above the untrimmed test. Near the ends the untrimmed test has slightly more power than the penalized test: a break with few observations on one side produces a small signal, which the penalty, largest at the ends, partly offsets. This is the cost of removing the end-cut preference under the null.

In panel (b), the error of the penalized estimator is positive or negative with nearly equal probability at every signal strength, as a uniform null density implies. The error of the untrimmed estimator points toward the near end of the sample at weak signals, and the error of the estimator of Baek (2024) points toward the middle with probability increasing in the signal strength toward $1 - k_0/n$. The trimmed maximizer is omitted from panel (b): because it is confined to $[0.15n, 0.85n]$, its error at $k_0 = 0.15n$ is never negative.

Across break sizes, the penalized test is close to the most powerful of the four tests both at a break near the end of the sample and at a break in the interior, while each of the other tests falls behind at one of them (Figure 6). At $k_0 = 0.05n$, outside the trimmed set, the untrimmed test is the most powerful and the penalized test follows it closely, whereas the power of the trimmed test and of the test of Baek (2024) grows only slowly with the break size. At $k_0 = 0.30n$, the trimmed test and the test of Baek (2024) are the most powerful and the penalized test follows them closely, whereas the untrimmed test falls behind.

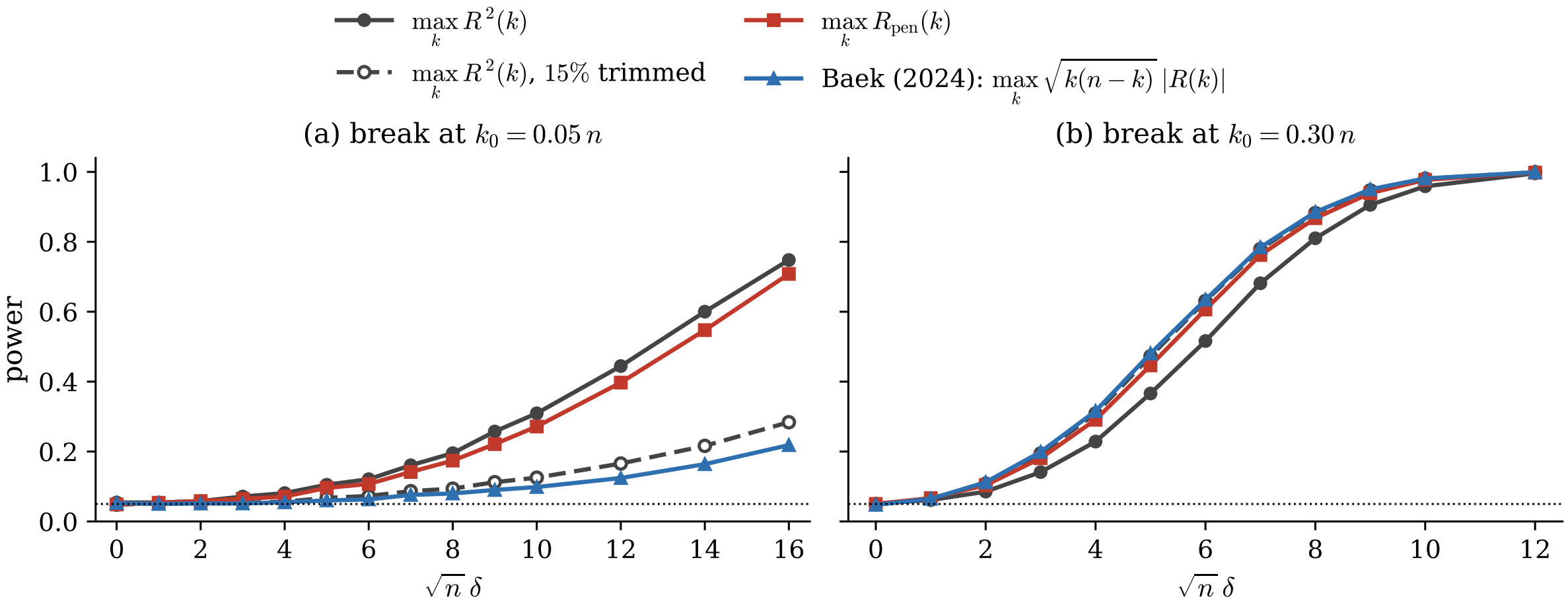

Figure 6: Power of the $5\%$ tests of no break against the break size $\sqrt{n}\delta$ at a fixed break date; $n = 1000$, 10,000 replications per point, critical values from 25,000 null replications.

## 6.2. TREES

The simulations compare CART and penalized CART in the setting of Proposition 9, where the covariate carries no signal. Recall that the two differ only in the criterion maximized in each node: $R^2$ for CART and $R^{\eta}_{\text{pen}}$ for penalized CART. As in Cattaneo, Klusowski, and Yu (2025), $x_i \sim \text{Uniform}(0, 1)$ is independent of $y_i \sim \mathcal{N}(0, 1)$, so $\mu = 0$. Trees of depth $K \in \{1, 3\}$ are grown by splitting every node with at least two observations, for $n$ from 500 to 50,000 (2,000 replications for $n \leq 2{,}000$, decreasing to 500 at $n = 50{,}000$). Figure 7 and Figure 8 report the smallest leaf $\hat{m}_K$ and the sup-norm error $\text{err}_K$.

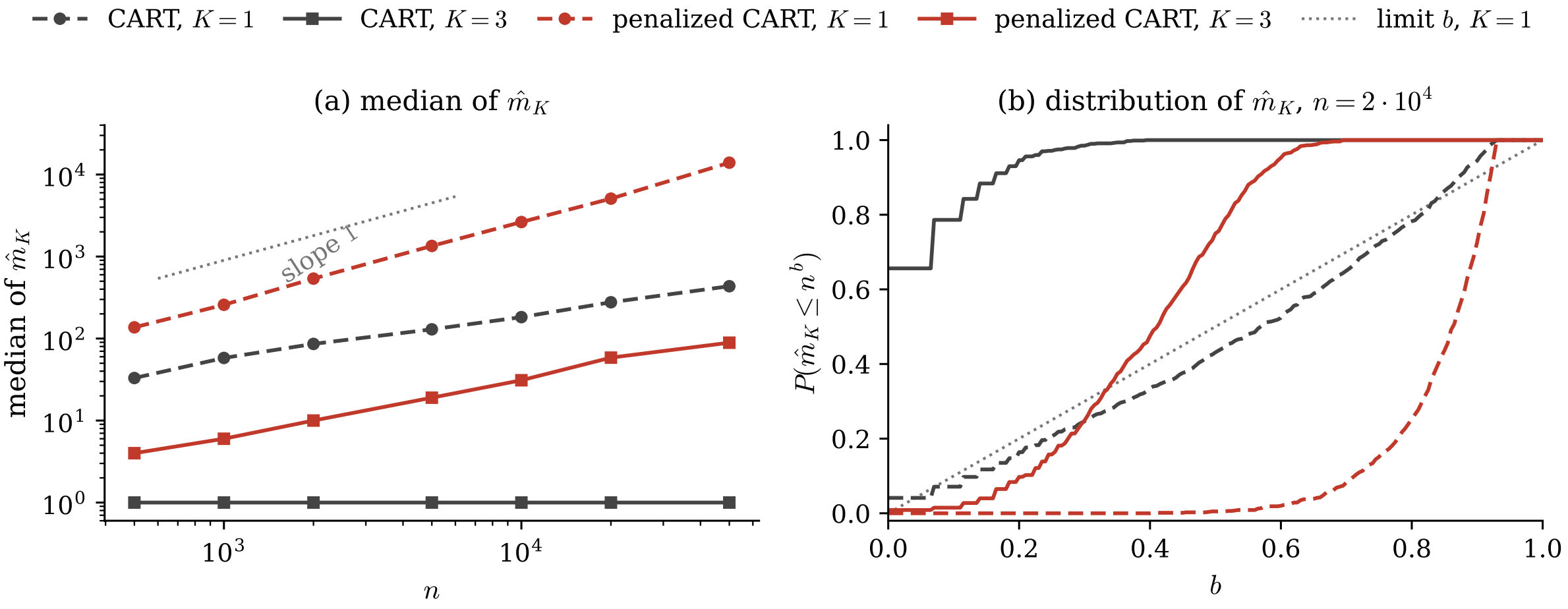

Figure 7: Smallest leaf $\hat{m}_K$ of CART (gray) and penalized CART (red) at depths $K = 1$ (dashed) and $K = 3$ (solid) in the pure-noise design. (a) Median against $n$, log-log scale, with a reference line of slope 1. (b) $P(\hat{m}_K \leq n^b)$ against $b$ at $n = 20{,}000$ (800 replications); dotted: the limit $b$ for $K = 1$ (Corollary 1).

The penalty removes the small leaves at depth one and makes them much rarer at depth three (Figure 7). At $K = 1$, the median smallest leaf grows linearly in $n$ under penalized CART and only like $n^{1/2}$ under CART, as Proposition 8 and Corollary 1 imply. At $K = 3$, it still grows with $n$ under penalized CART, though more slowly, while under CART at least half of the simulated trees have a leaf with a single observation, whatever the sample size.

Panel (b) shows the probability $P(\hat{m}_K \leq n^b)$, which by Proposition 9 tends to zero for every $b < 1$ under penalized CART and stays at least $b$ in the limit under CART. At $K = 1$, it is close to $b$ under CART and close to zero under penalized CART unless $b$ is close to one. At $K = 3$, small leaves are more frequent, because each additional split can cut off a small node. A leaf with only a few observations is then typical under CART and rare under penalized CART, although for larger $b$ the probability under penalized CART is still far from its limit of zero at this $n$.

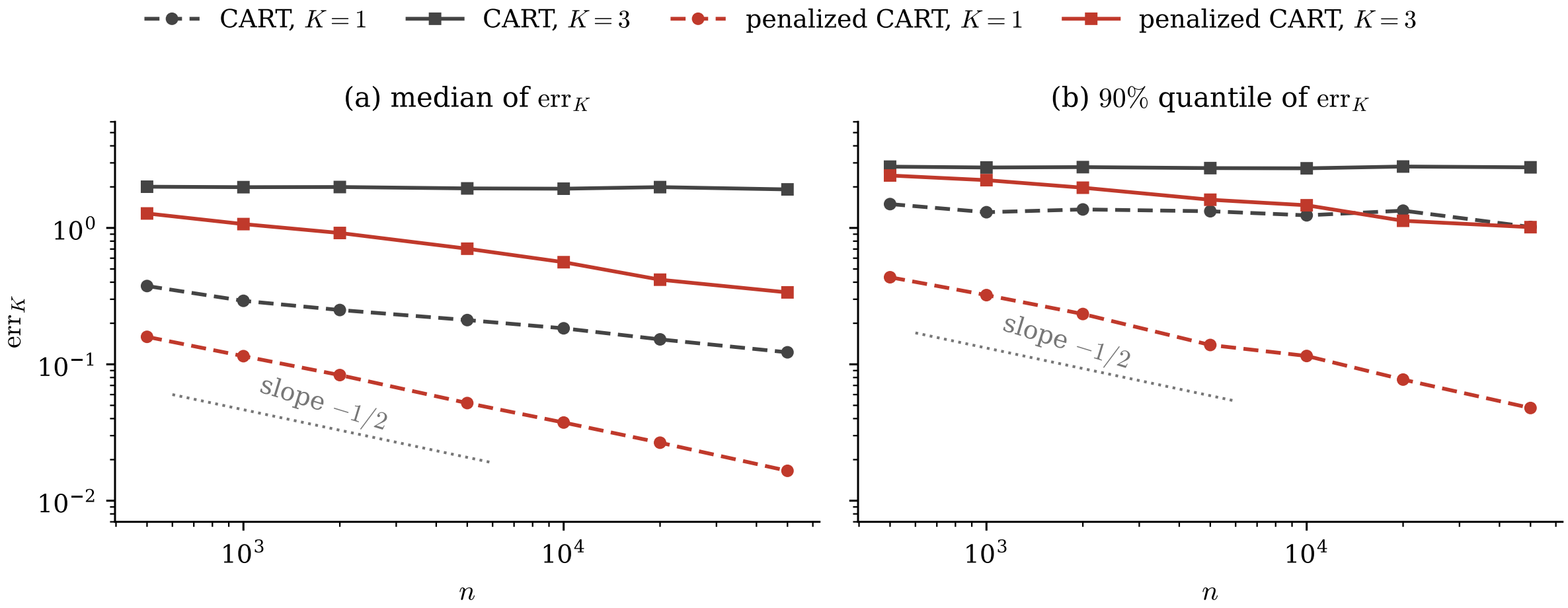

Figure 8: Sup-norm error $\mathrm{err}_K$ of CART (gray) and penalized CART (red) at depths $K = 1$ (dashed) and $K = 3$ (solid) in the pure-noise design against $n$, log-log scale, with reference lines of slope $-1/2$. (a) Median. (b) $90\%$ quantile.

By removing the small leaves, the penalty restores the polynomial convergence of the tree estimator (Figure 8). Under penalized CART, both quantiles of $\mathrm{err}_K$ decrease polynomially in $n$ at both depths, at the rate $n^{-1/2}$ for $K = 1$. Under CART they decrease more slowly at $K = 1$ and not at all at $K = 3$, where many trees have a leaf with a single observation.

## 7. CONCLUSION

The paper studies the joint asymptotic behavior of the maximum and the maximizer of a growing number of contrast statistics. Under the null of no break the maximizer is known to concentrate near the ends of the maximization domain, and the paper shows that the cause is the correlation between the statistics, which is much weaker near the ends than in the middle. Understanding the mechanism leads to a correction that is derived from this cause: each candidate is penalized by as much as the correlation structure favors it. Trimming the sample in structural break tests and imposing a minimum leaf size in regression trees, in contrast, address only the consequence, by excluding the candidates near the ends altogether.

While this paper focuses on a simple contrast (1), a standardized difference in means, the same phenomenon can be expected in other settings that maximize a growing number of statistics whose correlation structure varies markedly over the range of maximization. One example is the maximization over a grid of bandwidths in tests of monotonicity of a regression function. Exploring this further is left for future research.

# A. PROOFS

Throughout, $T := T_n$ and $u_k := T v_k = \log(k/(n-k))$. On this scale $u_1 = -T$, $u_{n-1} = T$, the correlation of Proposition 3 is $e^{-(u_k-u_j)/2}$, and the statistics converge to a stationary process whose correlation length does not depend on $n$.

PROOF *of Proposition 1* *Fix $j$ and $\tau$, and let $k$ be the number of observations in the node with $x_{ij} \leq \tau$. Since $n\bar{y} = k\bar{y}_L + (n-k)\bar{y}_R$, decomposing the total sum of squares gives*

$$n\Delta(\tau; j) = k(\bar{y}_L - \bar{y})^2 + (n-k)(\bar{y}_R - \bar{y})^2 = \frac{k(n-k)}{n}(\bar{y}_L - \bar{y}_R)^2,$$

*which is $\hat{\sigma}^2 R^2(\tau; j)$ by (1). Hence $\Delta(\tau; j) = \hat{\sigma}^2 R^2(\tau; j)/n$. The factor $\hat{\sigma}^2/n$ is computed from all observations in the node and depends on neither $\tau$ nor $j$, so $\Delta$ and $|R|$ have the same maximizers over $(\tau, j)$.* *Q.E.D.*

PROOF *of Proposition 3* *Let $S_k := \sum_{i \leq k} y_{(i)}$. Since $k\bar{y}_L = S_k$ and $(n-k)\bar{y}_R = S_n - S_k$, (1) gives $\hat{\sigma}R(k) = (S_k - (k/n)S_n)/\sqrt{k(n-k)/n}$. Subtracting a constant from every outcome leaves $S_k - (k/n)S_n$ unchanged, so let $\mathbb{E}y = 0$. For $j \leq k$, $S_j$ is a sum of $j$ of the $k$ independent terms of $S_k$, so $\operatorname{Cov}(S_j, S_k) = \sigma^2 j$, and likewise $\operatorname{Cov}(S_j, S_n) = \sigma^2 j$, $\operatorname{Cov}(S_k, S_n) = \sigma^2 k$ and $\operatorname{Var}(S_n) = \sigma^2 n$. Hence*

$$\operatorname{Cov}\left(S_j - \frac{j}{n}S_n, S_k - \frac{k}{n}S_n\right) = \sigma^2\left(j - \frac{jk}{n} - \frac{jk}{n} + \frac{jk}{n}\right) = \sigma^2\frac{j(n-k)}{n}.$$

*With $j = k$ this is $\sigma^2 k(n-k)/n$, so $\operatorname{Var}(\hat{\sigma}R(k)) = \sigma^2$. Dividing by $\sigma^2\sqrt{j(n-j)k(n-k)}/n$ gives the correlation $\sqrt{j(n-k)/(k(n-j))}$, which is $e^{-(u_k-u_j)/2}$ since $j/(n-j) = e^{u_j}$ and $k/(n-k) = e^{u_k}$.* *Q.E.D.*

PROOF *of Proposition 4* *$k/n \geq \alpha_n$ if and only if $k/(n-k) \geq \alpha_n/(1-\alpha_n)$, that is, $u_k \geq -\log((1-\alpha_n)/\alpha_n)$, where $u_k := \log(k/(n-k))$; since $u_{n-k} = -u_k$, $k/n \leq 1-\alpha_n$ if and only if $u_k \leq \log((1-\alpha_n)/\alpha_n)$. Dividing by $T_n$, the divisions with $\alpha_n \leq k/n \leq 1-\alpha_n$ are exactly those with $|v_k| \leq \gamma_n(\alpha_n)$. For the limits, $\gamma_n(\alpha_n) = (\log(1/\alpha_n) + \log(1-\alpha_n))/\log(n-1)$ with $\log(1-\alpha_n) \in$*

*$[-\log 2, 0]$, so $\gamma_n(\alpha_n) \to 0$ if and only if $\log(1/\alpha_n)/\log n \to 0$, which is (i); and for $\alpha_n = n^{c-1}$, $\log(1/\alpha_n) = (1-c)\log n$, which gives (ii).* *Q.E.D.*

The proofs of Theorem 1 and Proposition 5 use the following four lemmas.

Lemma 1 — Time change: *Let $\{B(t) : 0 \le t \le 1\}$ be a Brownian bridge and set*

$$U(u) := \frac{B(t(u))}{\sqrt{t(u)(1-t(u))}}, \qquad t(u) := \frac{e^u}{1+e^u}, \quad u \in \mathbb{R}.$$

*Then $U$ is a stationary Gaussian process with mean zero, unit variance and*

$$\mathrm{Cov}(U(u), U(v)) = e^{-|u-v|/2}, \qquad u, v \in \mathbb{R},$$

*that is, a stationary Ornstein–Uhlenbeck process.*

Proof *$U$ is Gaussian with mean zero, being a linear functional of $B$. For $t \le t'$, $\mathrm{Cov}(B(t), B(t')) = t(1-t')$, so for $u = \log(t/(1-t)) \le v = \log(t'/(1-t'))$,*

$$\mathrm{Cov}(U(u), U(v)) = \sqrt{\frac{t(1-t')}{t'(1-t)}} = \sqrt{\frac{e^u}{e^v}} = e^{-(v-u)/2},$$

*using $t/(1-t) = e^u$. Taking $u = v$ gives unit variance, and a Gaussian process whose covariance depends only on $u - v$ is stationary.* *Q.E.D.*

The proof of Theorem 1 uses three further lemmas.

Lemma 2 — Maximum of the Ornstein–Uhlenbeck process: *Let $U$ be as in Lemma 1, and $b$ and $G$ as in (7) and (6).*

*(i) For every $x \in \mathbb{R}$, $\lim_{T\to\infty} P\left(\sup_{|u|\le T} U(u)^2 - b(T) \le x\right) = P(G \le x)$.*

*(ii) For all $a \in \mathbb{R}$, $\delta > 0$ and $x > 0$, $P\left(\sup_{a\le u\le a+\delta} |U(u)| > x\right) \le 2\exp\left(-e^{-\delta}x^2/2\right)$.*

Proof (i). *In the notation of Csörgő and Révész (1981), Section 1.9, $U_\alpha(t) := W(e^{\alpha t})e^{-\alpha t/2}$, $t \in \mathbb{R}$, for a Wiener process $W$ and $\alpha > 0$, is a stationary Gaussian* *process with mean zero and covariance $e^{-\alpha|t-s|/2}$ and continuous paths. So $U$ has the law of $U_1$, whereas their Theorem 1.9.1 is stated for $U_2$. Since $U_2(t) = U_1(2t)$ and $U_1$ is stationary, $\sup_{|u|\leq T}|U(u)|$ has the law of $\sup_{0\leq u\leq 2T}|U_1(u)| = \sup_{0\leq t\leq T}|U_2(t)|$. By that theorem (Darling and Erdős), for every $y \in \mathbb{R}$,*

$$P\left(\sup_{|u|\leq T}|U(u)| \leq a(y,T)\right) \to \exp(-2e^{-y}),$$

$$a(y,T) := \frac{y + 2\log T + (1/2)\log\log T - (1/2)\log\pi}{\sqrt{2\log T}}.$$

*For $T$ large $a(y,T) \geq 0$, so the event in the display is $\left\{\sup_{|u|\leq T} U(u)^2 \leq a(y,T)^2\right\}$, and $a(y,T)^2 = b(T) + 2y + r_T(y)$ with $r_T(y) := (y + (1/2)\log\log T - (1/2)\log\pi)^2/(2\log T) \to 0$. Hence $P\left(\sup_{|u|\leq T} U(u)^2 - b(T) \leq 2y + r_T(y)\right) \to \exp(-2e^{-y}) = P(G \leq 2y)$. Since $r_T(y) \geq 0$, $r_T(y) \to 0$ for every $y$ and the limit is continuous in $y$, the same holds with $r_T(y)$ removed, which is the claim with $x = 2y$.*

(ii). *Let $V(u) := e^{u/2}U(u)$. It is a Gaussian process with mean zero and $\mathrm{Cov}(V(u),V(v)) = e^{(u+v)/2-|u-v|/2} = e^{\min(u,v)}$. Hence, for $u \leq v$, the increment $V(v) - V(u)$ is uncorrelated with every $V(u')$, $u' \leq u$, and so independent of $(V(u'))_{u'\leq u}$; it is normal with mean zero, so $\mathbb{E}e^{\theta(V(v)-V(u))} \geq 1$ for every $\theta$.*

*Fix a grid $a \leq u_0 \leq \ldots \leq u_m \leq a + \delta$, $\theta > 0$ and $z \in \mathbb{R}$. By the above, $X_k := e^{\theta V(u_k)}$, $k = 0, \ldots, m$, is a positive submartingale, and with $r := e^{\theta z}$, $\left\{\max_{j\leq m} V(u_j) \geq z\right\} = \left\{\max_{k\leq m} X_k \geq r\right\}$. The maximum inequality for submartingales, $rP\left(\max_{k\leq m} X_k \geq r\right) \leq \mathbb{E}X_m^+$ (Kallenberg (2021)), and $\mathbb{E}e^{\theta V(u_m)} = \exp(\theta^2 e^{u_m}/2)$, $V(u_m)$ being normal with mean zero and variance $e^{u_m}$, give*

$$P\left(\max_{j\leq m} V(u_j) \geq z\right) \leq e^{-\theta z}\mathbb{E}e^{\theta V(u_m)} = \exp(\theta^2 e^{u_m}/2 - \theta z) \leq$$

$$\leq \exp(\theta^2 e^{a+\delta}/2 - \theta z),$$

*and the same holds for $-V$. If $|U(u_j)| > x$ then $|V(u_j)| \geq xe^{a/2}$. So with $z = xe^{a/2}$ and $\theta = xe^{-a/2-\delta}$, for which $\theta^2 e^{a+\delta}/2 - \theta z = -e^{-\delta}x^2/2$,*

$$P\left(\max_{j \le m} |U(u_j)| > x\right) \le 2\exp(-e^{-\delta}x^2/2).$$

*Apply this to the grids $u_j = a + \delta j 2^{-N}$, $j = 0, \ldots, 2^N$. The events $\{\max_j |U(u_j)| > x\}$ increase with $N$ and, the paths of $U$ being continuous, their union contains $\{\sup_{a \le u \le a+\delta} |U(u)| > x\}$, which gives the claim.* *Q.E.D.*

Lemma 3 — Decoupling: *Let $\ell > 0$, $a \in \mathbb{R}$, and let $E$ and $F$ be events determined by $\{U(u) : u \le a\}$ and by $\{U(u) : u \ge a + \ell\}$ respectively. Then*

$$|P(E \cap F) - P(E)P(F)| \le d(\ell) := \frac{1}{2}\sqrt{-\log(1 - e^{-\ell})}.$$

*Consequently, if $E_1, \ldots, E_m$ are determined by the values of $U$ on sets $A_1, \ldots, A_m$ with $\sup A_i + \ell \le \inf A_{i+1}$, then $|P(E_1 \cap \ldots \cap E_m) - P(E_1) \cdots P(E_m)| \le (m - 1)d(\ell)$.*

Proof *If $W$ is a standard Brownian motion, $e^{-u/2}W(e^u)$ has covariance $e^{-(u+v)/2}\min(e^u, e^v) = e^{-|u-v|/2}$, so $U$ has the law of a time-changed and scaled Brownian motion and is a Markov process. Let $\xi := U(a)$ and $\eta := U(a + \ell)$. By the Markov property at $a$, $P(E \mid \xi, \eta, F) = P(E \mid \xi) =: K_1(\xi)$, and by the Markov property at $a + \ell$, $P(F \mid \xi, \eta) = P(F \mid \eta) =: K_2(\eta)$. Hence $P(E \cap F) = \mathbb{E}\, K_1(\xi)K_2(\eta)$, while $P(E)P(F) = \mathbb{E}\, K_1(\xi')K_2(\eta')$ for $(\xi', \eta')$ with independent components and the marginals of $(\xi, \eta)$. Since $0 \le K_1 K_2 \le 1$, the difference is at most the total variation distance between the two bivariate laws. $(\xi, \eta)$ is bivariate normal with unit variances and correlation $\rho = e^{-\ell/2}$, whose Kullback–Leibler divergence from the product of its marginals is $-(1/2)\log(1 - \rho^2)$, and Pinsker’s inequality bounds the total variation distance by the square root of half the divergence. The consequence follows by applying the bound $m - 1$ times, to $E_1 \cap \ldots \cap E_i$ and $E_{i+1}$.* *Q.E.D.*

Lemma 4 — Gumbel choice: *Let $G_1, ..., G_m$ be i.i.d. with the law (6), $p_1, ..., p_m > 0$, $p := \sum_i p_i$, $M := \max_i(G_i + 2 \log p_i)$ and $J := \arg\max_i(G_i + 2 \log p_i)$. Then for every $j$ and $x$,*

$$P(J = j, M \leq x) = \left(\frac{p_j}{p}\right) \exp\left(-2pe^{-x/2}\right) :$$

*$J$ and $M$ are independent, $P(J = j) = p_j/p$, and $M$ has the law of $G + 2 \log p$.*

Proof *$P(G_i + 2 \log p_i \leq x) = \exp\left(-2p_i e^{-x/2}\right)$, with density $p_i e^{-x/2} \exp\left(-2p_i e^{-x/2}\right)$. Hence*

$$P(J = j, M \leq x) = \int_{-\infty}^{x} p_j e^{-t/2} \prod_{i=1}^{m} \exp\left(-2p_i e^{-t/2}\right) dt =$$

$$= p_j \int_{-\infty}^{x} e^{-t/2} \exp\left(-2pe^{-t/2}\right) dt = \left(\frac{p_j}{p}\right) \exp\left(-2pe^{-x/2}\right).$$

*Q.E.D.*

Proof *of Theorem 1 and Proposition 5* Step 0: reduction. *Subtracting a constant from every outcome leaves $\bar{y}_L - \bar{y}_R$ in (1) unchanged, and multiplying every outcome by a positive constant multiplies $\bar{y}_L - \bar{y}_R$ and $\hat{\sigma}$ by it, so $R$ is invariant under both; let $\mathbb{E}y = 0$ and $\sigma = 1$. Under the null hypothesis $y_{(1)}, ..., y_{(n)}$ are i.i.d. with the law of $y$. Let $S_k := \sum_{i \leq k} y_{(i)}$ and*

$$Z_k := \frac{|S_k - (k/n)S_n|}{\sqrt{k(n-k)/n}},$$

*so that, on the event $\{\hat{\sigma}^2 > 0\}$ on which $R$ is defined,*

$$|R(k)| = Z_k/\hat{\sigma}, \qquad 1 \leq k \leq n - 1. \tag{11}$$

*Since $\hat{\sigma}$ does not depend on $k$ and is strictly positive there, $R^2(k)$ and $Z_k^2$ have the same maximizers, ties included.*

*Steps 1 to 6 prove part (ii) of Proposition 5 with $Z$ in place of $R$, Step 7 derives from it Theorem 1 with $Z$ in place of $R$, and Steps 8 and 9 transfer both results to $R$; (24) below gives $P(\hat{\sigma}^2 > 0) \to 1$. Since $\hat{\sigma}^2$ depends on the outcomes only through their multiset, it is unaffected by the reordering, and Step 8 computes it from $y_1, \ldots, y_n$.*

Step 1: Gaussian approximation. *The proof concerns probabilities of events determined by the ordered outcomes. These depend only on the law of $\left(y_{(1)}, \ldots, y_{(n)}\right)$, so the ordered outcomes may be replaced by the first $n$ terms of any i.i.d. sequence with the law of $y$. By Csörgő and Révész (1981), Theorem 2.6.3 (Major (1976); Komlós, Major, and Tusnády (1976)), since $y$ has mean zero, unit variance and $\mathbb{E}|y|^\nu < \infty$ with $\nu > 2$, there is a probability space carrying an i.i.d. sequence with the law of $y$, again denoted $y_{(1)}, y_{(2)}, \ldots$, and a standard Brownian motion $W$ such that $|S_k - W(k)|/k^{1/\nu} \to 0$ almost surely. A sequence converging to zero is bounded, so*

$$\Xi := \sup_{k \geq 1} |S_k - W(k)|/k^{1/\nu} < \infty \quad \text{almost surely.}$$

*With $t(u)$ as in Lemma 1, let*

$$\beta_n(t) := \frac{W(nt) - tW(n)}{\sqrt{n}}, \quad t \in [0, 1], \qquad U_n(u) := \frac{\beta_n(t(u))}{\sqrt{t(u)(1 - t(u))}}, \quad u \in \mathbb{R}.$$

*By Brownian scaling $\beta_n$ is a Brownian bridge, so by Lemma 1 the process $U_n$ has the law of $U$ for every $n$. Since $t(u_k) = k/n$, $U_n(u_k) = (W(k) - (k/n)W(n))/\sqrt{k(n-k)/n}$, and therefore*

$$|Z_k - |U_n(u_k)|| \leq \Xi \, \frac{k^{1/\nu} + (k/n)n^{1/\nu}}{\sqrt{k(n-k)/n}}, \qquad 1 \leq k \leq n - 1. \tag{12}$$

*For $k \leq n/2$ the right-hand side is at most $\sqrt{2}\,\Xi\left(k^{1/\nu - 1/2} + n^{1/\nu - 1/2}\right)$, so*

$$Z_k \leq |U_n(u_k)| + 2\sqrt{2}\,\Xi, \qquad 1 \leq k \leq n/2. \tag{13}$$

*Let $k_n := \lceil (\log n)^2 \rceil$ and fix $\varepsilon \in (0, 1/2 - 1/\nu)$. For $k_n \leq k \leq n/2$ the right-hand side of (12) is at most $2\sqrt{2}\,\Xi\, k_n^{1/\nu - 1/2}$, and for $n/2 \leq k \leq n - n^{1-2\varepsilon}$ it is at most $2\,\Xi\, n^{1/\nu}/\sqrt{n^{1-2\varepsilon}/2} = 2\sqrt{2}\,\Xi\, n^{1/\nu - 1/2 + \varepsilon}$. Both bounds are $o_p\left((\log \log n)^{-1/2}\right)$.*

*Moreover,* $\sup_{|u| \leq T} U_n(u)^2 = b(T) + O_p(1) = O_p(\log \log n)$ *by part (i) of Lemma 2, because* $U_n$ *has the law of* $U$ *for every* $n$*. Since* $\left|z^2 - w^2\right| \leq |z - w|(2w + |z - w|)$ *for* $z, w \geq 0$*,*

$$\max_{k_n \leq k \leq n - n^{1-2\varepsilon}} \left| Z_k^2 - U_n(u_k)^2 \right| = o_p(1). \tag{14}$$

Reversal. *The divisions near the other end are covered by symmetry. The reversed sample* $\left(y_{(n)}, \ldots, y_{(1)}\right)$ *has the law of the sample, and its statistic at the division* $k$ *is* $Z_{n-k}$*, since* $S_k - (k/n)S_n = -((S_n - S_k) - ((n-k)/n)S_n)$*. Hence* $(Z_k)_{k=1}^{n-1}$ *and* $(Z_{n-k})_{k=1}^{n-1}$ *have the same law, and as* $u_{n-k} = -u_k$*, every statement below about the law of* $(Z_k)_{k=1}^{n-1}$ *holds with* $k$ *and* $u_k$ *replaced by* $n - k$ *and* $-u_k$*.*

Step 2: the extreme divisions. *For every* $z \in \mathbb{R}$*,*

$$\lim_{n \to \infty} P\left( \max_{k < k_n \text{ or } k > n - k_n} Z_k^2 > b(T) + z \right) = 0. \tag{15}$$

*By reversal it suffices to consider* $k < k_n$*. Let* $\ell_n := \log(2k_n)$*. For* $k < k_n \leq n/2$*,* $k/(n-k) \leq 2k_n/(n-1)$*, so* $-T \leq u_k \leq -T + \ell_n$*, and by (13)* $Z_k^2 \leq 2U_n(u_k)^2 + 16\Xi^2$*. By stationarity* $\sup_{|u+T| \leq \ell_n} U_n(u)^2$ *has the law of* $\sup_{|u| \leq \ell_n} U(u)^2$*, which is* $b(\ell_n) + O_p(1)$ *by part (i) of Lemma 2, as* $\ell_n \to \infty$*. Hence* $\max_{k < k_n} Z_k^2 \leq 2b(\ell_n) + O_p(1)$*. Since* $\ell_n = 2 \log \log n + O(1)$*,* $b(\ell_n) = O(\log \log \log n)$*, while* $b(T)$ *is of order* $\log \log n$*, so*

$$b(T) - 2b(\ell_n) \to \infty, \tag{16}$$

*which gives (15).*

Step 3: grid and continuum. *The process* $U_n$ *varies little between neighboring divisions: with* $D_n := \{(u, u') : k_n/n \leq t(u), t(u') \leq 1 - k_n/n, |t(u) - t(u')| \leq 1/n\}$*,*

$$\sup_{(u,u') \in D_n} \left| U_n(u)^2 - U_n(u')^2 \right| = o_p(1). \tag{17}$$

*For a standard Brownian motion $B$ and $x > 0$, $P(\sup_{0 \le s \le 1} |B(s)| > x) \le 2e^{-x^2/2}$, by the argument in the proof of part (ii) of Lemma 2 applied to the positive submartingales $e^{\pm xB(s)}$ with $\mathbb{E}e^{\pm xB(1)} = e^{x^2/2}$. A union bound over $k < n$ with $x = 2\sqrt{\log n}$ gives*

$$P\left(\max_{0 \le k < n} \sup_{0 \le s \le 1} |W(k+s) - W(k)| > 2\sqrt{\log n}\right) \le \frac{2}{n}.$$

*On the complement of this event $|W(r) - W(r')| \le 6\sqrt{\log n}$ for all $r, r' \in [0, n]$ with $|r - r'| \le 1$, and $|W(n)| \le 2n\sqrt{\log n}$, so that $|\beta_n(t) - \beta_n(t')| \le 8\sqrt{\log n/n}$ whenever $|t - t'| \le 1/n$. Let $(u, u') \in D_n$, $t := t(u)$, $t' := t(u')$ and $g(t) := t(1 - t)$. Then*

$$U_n(u) - U_n(u') = \frac{\beta_n(t) - \beta_n(t')}{\sqrt{g(t)}} + U_n(u')\frac{\sqrt{g(t')} - \sqrt{g(t)}}{\sqrt{g(t)}}.$$

*Since $g(t) \ge k_n/(2n)$, the first term is at most $8\sqrt{2 \log n/k_n} \le 8\sqrt{2}(\log n)^{-1/2}$ in absolute value. Since $\left|\sqrt{g(t')} - \sqrt{g(t)}\right|\sqrt{g(t)} \le |g(t') - g(t)| \le |t - t'| \le 1/n$, the second is at most $|U_n(u')|/(ng(t)) \le 2|U_n(u')|/k_n$. Both $u$ and $u'$ lie in $[-T, T]$, where $\sup_{|u| \le T} |U_n(u)| = O_p(\sqrt{\log \log n})$, so multiplying by $|U_n(u)| + |U_n(u')|$ gives (17).*

Step 4: joint limit within one range. *Let $-1 \le a_1 \le b_1 \le a_2 \le \cdots \le a_m \le b_m \le 2\varepsilon$ and $z_1, \ldots, z_m \in \mathbb{R}$ be fixed, and let $J_i := [a_i T + \ell_n, b_i T - \ell_n]$, which is empty if $a_i = b_i$. Then*

$$\lim_{n \to \infty} P(Z_k^2 \le b(T) + z_i \text{ for all } k \text{ with } u_k \in J_i, i \le m) = \tag{18}$$

$$= \prod_{i=1}^{m} \exp\left(-(b_i - a_i)e^{-z_i/2}\right). \tag{19}$$

*Intervals with $a_i = b_i$ contribute the factor one to both sides, so let $a_i < b_i$ for every $i$. The limit is first shown for $U_n$. By stationarity $\sup_{u \in J_i} U_n(u)^2$ has the law* *of* $\sup_{|u| \leq T_i} U(u)^2$ *with* $T_i := (b_i - a_i)T/2 - \ell_n$. *Since* $\ell_n = o(T)$, $T_i \to \infty$ *and* $b(T_i) - b(T) \to 2\log((b_i - a_i)/2)$, *so part (i) of Lemma 2 gives, for every* $i \leq m$,

$$P\left(\sup_{u \in J_i} U_n(u)^2 \leq b(T) + z_i\right) \to P(G \leq z_i - 2\log((b_i - a_i)/2)) =$$

$$= \exp\left(-(b_i - a_i)e^{-z_i/2}\right).$$

*Consecutive intervals* $J_i$ *and* $J_{i+1}$ *are at least* $\ell_n$ *apart, so by Lemma 3 the probability that all* $m$ *events occur differs from the product of their probabilities by at most* $(m-1)d(\ell_n) \to 0$. *This is (18) with* $\sup_{u \in J_i} U_n(u)^2$ *in place of* $\max_{k:u_k \in J_i} Z_k^2$.

*It remains to compare the two. For* $n$ *large, every* $u \in J_i$ *satisfies* $k_n/n \leq t(u) \leq 1 - n^{-2\varepsilon}$, *because* $e^{-T+\ell_n} = 2k_n/(n-1)$ *and* $e^{2\varepsilon T - \ell_n} = (n-1)^{2\varepsilon}/(2k_n)$. *The divisions with* $u_k \in J_i$ *are therefore in the range of (14), every* $u \in J_i$ *is in the range of* $u$ *and* $u'$ *in* $D_n$, *and, the length of* $J_i$ *tending to infinity, there is a division* $k$ *with* $u_k \in J_i$ *and* $|t(u) - k/n| \leq 1/n$. *Hence* $\max_{k:u_k \in J_i} Z_k^2 = \sup_{u \in J_i} U_n(u)^2 + o_p(1)$ *for every* $i \leq m$, *and since the limit in (18) is continuous in* $(z_1, ..., z_m)$, *(18) follows.*

Step 5: joint limit across ranges. *Equation (18) also holds for* $-1 \leq a_1 \leq b_1 \leq a_2 \leq \cdots \leq a_m \leq b_m \leq 1$ *if each* $[a_i, b_i]$ *is contained in one of the ranges* $[-1, -2\varepsilon]$, $[-\varepsilon, \varepsilon]$ *and* $[2\varepsilon, 1]$. *If all of them are in the same range, this is Step 4, combined with reversal for the range* $[2\varepsilon, 1]$. *It remains to show that the maxima over different ranges are asymptotically independent.*

*Let* $m_n := \lfloor ne^{-2\varepsilon T} \rfloor$. *Split the ordered outcomes into the first* $m_n$, *the last* $m_n$ *and the ones between, three independent blocks with sums* $s_1$, $s_3$ *and* $s_2$, *and let* $Z_k^{(j)}$ *be* $Z_k$ *computed from the sample in which the outcomes outside block* $j$ *are replaced by zero. A block with sum* $s$ *whose indices all exceed* $k$ *contributes* $-(k/n)s$ *to* $S_k - (k/n)S_n$, *and one whose indices are all at most* $k$ *contributes* $(1 - k/n)s$. *After division by* $\sqrt{k(n-k)/n}$ *the two contributions are* $-n^{-1/2}s\, e^{u_k/2}$ *and* $n^{-1/2}s\, e^{-u_k/2}$. *By Chebyshev's inequality* $s_1$ *and* $s_3$ *are* $O_p(\sqrt{m_n}) = O_p(\sqrt{n}e^{-\varepsilon T})$, *and* $s_2 = O_p(\sqrt{n})$.

*If* $u_k \leq -2\varepsilon T$, *then* $k = e^{u_k}(n-k) \leq m_n$, *so blocks 2 and 3 lie to the right of* $k$; *if* $|u_k| \leq \varepsilon T$ *and* $n$ *is large, then* $m_n \leq k \leq n - m_n$, *so blocks 1 and 3 lie on the* *two sides of $k$; if $u_k \geq 2\varepsilon T$, then $n - k \leq m_n$, so blocks 1 and 2 lie to the left of $k$. Therefore*

$$\max_{u_k \leq -2\varepsilon T} \left| Z_k - Z_k^{(1)} \right| \leq n^{-1/2}(|s_2| + |s_3|)e^{-\varepsilon T} = O_p\left(e^{-\varepsilon T}\right),$$

$$\max_{|u_k| \leq \varepsilon T} \left| Z_k - Z_k^{(2)} \right| \leq n^{-1/2}(|s_1| + |s_3|)e^{\varepsilon T/2} = O_p\left(e^{-\varepsilon T/2}\right),$$

$$\max_{u_k \geq 2\varepsilon T} \left| Z_k - Z_k^{(3)} \right| \leq n^{-1/2}(|s_1| + |s_2|)e^{-\varepsilon T} = O_p\left(e^{-\varepsilon T}\right).$$

*Since $e^{-\varepsilon T/2}\sqrt{b(T)} \to 0$, for every $\eta > 0$, with probability tending to one, $Z_k^2 \leq b(T) + z_i$ implies $\left(Z_k^{(j)}\right)^2 \leq b(T) + z_i + \eta$, and conversely, for all $i \leq m$ and all $k$ with $u_k \in J_i$, where $j$ is the block that belongs to the range of $[a_i, b_i]$. The three families $\left(Z_k^{(j)}\right)_k, j = 1, 2, 3$, are independent. So up to a term that tends to zero, the probability in (18) lies between the products over the three ranges of the probabilities of the same event for the intervals of one range, taken at the levels $z_i - 2\eta$ and $z_i + 2\eta$. By Step 4 these products converge to the right-hand side of (18) at $z_i - 2\eta$ and $z_i + 2\eta$, and letting $\eta \to 0$ gives the claim.*

Step 6: regional maxima for $Z$. *For all $-1 \leq a_1 \leq b_1 \leq a_2 \leq \cdots \leq a_m \leq b_m \leq 1$ and $z_1, \ldots, z_m \in \mathbb{R}$,*

$$\lim_{n \to \infty} P\left(Z_k^2 \leq b(T) + z_i \text{ for all } k \text{ with } a_i T \leq u_k \leq b_i T, i \leq m\right) = \tag{20}$$

$$= \prod_{i=1}^{m} \exp\left(-(b_i - a_i)e^{-z_i/2}\right). \tag{21}$$

*Let $E_n$ be the event in (20). The nonempty intersections of $[a_i, b_i]$ with the three ranges of Step 5 are called the pieces of bin $i$; as the gaps $[-2\varepsilon, -\varepsilon]$ and $[\varepsilon, 2\varepsilon]$ between the ranges have total length $2\varepsilon$, the total length $\lambda_i$ of the pieces of bin $i$ satisfies $b_i - a_i - 2\varepsilon \leq \lambda_i \leq b_i - a_i$. Let $E_n'$ be the event that $Z_k^2 \leq b(T) + z_i$ for all $i \leq m$ and all $k$ with $u_k \in [aT + \ell_n, bT - \ell_n]$ for a piece $[a, b]$ of bin $i$. Then $E_n \subseteq E_n'$, and by Step 5 $P(E_n') \to \prod_{i=1}^{m} \exp\left(-\lambda_i e^{-z_i/2}\right)$.*

*Let $z := \min_{i \le m} z_i$. If $E'_n$ occurs and $E_n$ does not, then $Z_k^2 > b(T) + z$ for a division $k$ of one of the following kinds.*

*(i) $k < k_n$ or $k > n - k_n$. The probability that such a $k$ exists tends to zero by (15).*

*(ii) $k_n \le k \le n - k_n$ and $|u_k - cT| \le \ell_n$ for an endpoint $c$ of a piece or of a range. There are finitely many such $c$. By reversal and since $n^{1-2\varepsilon} \le n/2$ for $n$ large, it suffices to consider $k \le n - n^{1-2\varepsilon}$. By (14) the maximum of $Z_k^2$ over these $k$ is at most $\sup_{|u-cT| \le \ell_n} U_n(u)^2 + o_p(1)$, which has the law of $\sup_{|u| \le \ell_n} U(u)^2 + o_p(1) = b(\ell_n) + O_p(1)$. By (16) the probability that it exceeds $b(T) + z$ tends to zero.*

*(iii) $u_k \in [-2\varepsilon T + \ell_n, -\varepsilon T - \ell_n]$ or $u_k \in [\varepsilon T + \ell_n, 2\varepsilon T - \ell_n]$. By (18) with $m = 1$, for each of the two intervals the probability that such a $k$ exists tends to $1 - \exp\left(-\varepsilon e^{-z/2}\right) \le \varepsilon e^{-z/2}$.*

*Hence $\limsup_{n \to \infty} P(E'_n \setminus E_n) \le 2\varepsilon e^{-z/2}$, and*

$$
\prod_{i=1}^{m} \exp\left(-\lambda_i e^{-z_i/2}\right) - 2\varepsilon e^{-z/2} \le \liminf_{n \to \infty} P(E_n) \le
$$

$$
\le \limsup_{n \to \infty} P(E_n) \le \prod_{i=1}^{m} \exp\left(-\lambda_i e^{-z_i/2}\right).
$$

*The probability $P(E_n)$ does not depend on $\varepsilon$, and $\lambda_i \to b_i - a_i$ as $\varepsilon \to 0$, which gives (20).*

*For the bins of Proposition 5, the right-hand side of (20) is $\prod_{j=1}^{m} P\left(G_j + 2 \log p_j \le z_j\right)$ with independent $G_j$, a continuous distribution function, so (20) is part (ii) of Proposition 5 with $Z$ in place of $R$.*

Step 7: the end-cut law for $Z$. *Let $M_n := \max_{1 \le k \le n-1} Z_k^2 - b(T)$. By (20) with the single bin $[-1, 1]$, $P(M_n \le x) \to \exp\left(-2e^{-x/2}\right)$ for every $x \in \mathbb{R}$, so $M_n \xrightarrow{d} G$ and*

$$
\max_{1 \le k \le n-1} Z_k^2 = b(T) + O_p(1) = O_p(\log \log n). \tag{22}
$$

*For all $-1 \le a \le b \le 1$ and $x \in \mathbb{R}$,*

$$\lim_{n\to\infty} P(aT \le u_{\hat{k}} \le bT, M_n \le x) = \left(\frac{b-a}{2}\right) \exp\left(-2e^{-x/2}\right). \tag{23}$$

*For $b - a = 2$ this is the limit of $P(M_n \le x)$. Let $0 < b - a < 2$ and $p := (b - a)/2$, and let $M_n^{\text{in}}$ and $M_n^{\text{out}}$ be the maxima of $Z_k^2 - b(T)$ over the divisions with $aT \le u_k \le bT$ and over those with $u_k \le aT$ or $u_k \ge bT$. Equation (20) with the bins $[-1, a]$, $[a, b]$, $[b, 1]$ and the levels $z'$, $z$, $z'$ gives*

$$P(M_n^{\text{in}} \le z, M_n^{\text{out}} \le z') \to \exp\left(-2pe^{-z/2}\right) \exp\left(-2(1-p)e^{-z'/2}\right)$$

*for all $z, z' \in \mathbb{R}$, so $\left(M_n^{\text{in}}, M_n^{\text{out}}\right) \xrightarrow{d} (G_1 + 2\log p, G_2 + 2\log(1-p))$ with $G_1, G_2$ independent with the law (6). Since $M_n = \max\{M_n^{\text{in}}, M_n^{\text{out}}\}$ and $\hat{k}$ is a maximizer of $Z_k$,*

$$\{aT \le u_{\hat{k}} \le bT, M_n \le x\} \subseteq \{M_n^{\text{out}} \le M_n^{\text{in}} \le x\},$$

$$\{u_{\hat{k}} \notin [aT, bT], M_n \le x\} \subseteq \{M_n^{\text{in}} \le M_n^{\text{out}} \le x\}.$$

*The coordinates of the limit are independent with continuous laws, so ties have probability zero in the limit, and by the continuous mapping theorem and Lemma 4 the probabilities of the two events on the right converge to $p \exp\left(-2e^{-x/2}\right)$ and $(1-p)\exp\left(-2e^{-x/2}\right)$. These add up to $\exp\left(-2e^{-x/2}\right) = \lim_{n\to\infty} P(M_n \le x)$, and $P(M_n \le x)$ is the sum of the probabilities of the two events on the left, so each of the latter has the limit of its bound, which is (23). For $a = b$, $[a, b]$ is contained in an interval $[a', b'] \subseteq [-1, 1]$ of length $\delta$ for every $\delta \in (0, 1)$, so the limit superior of the left-hand side of (23) is at most $\delta/2$, and hence zero.*

Step 8: the scale estimate. *Let $X_i := y_i^2 - 1$ and $p := \min\{\nu/2, 2\}$, so that $\mathbb{E}X_i = 0$, $1 < p \le 2$ and $\mathbb{E}|X_1|^p < \infty$. Split $n^{-1}\sum_{i\le n} X_i$ into the average of the terms $X_i$ with $|X_i| \le n$, the others being replaced by zero, and the average of the remaining terms. Since $x^2 \le n^{2-p}|x|^p$ for $|x| \le n$, the first average has variance at most $n^{1-p}\mathbb{E}|X_1|^p$; since $|x| \le n^{1-p}|x|^p$ for $|x| > n$, the second has mean absolute value at most $n^{1-p}\mathbb{E}|X_1|^p$. The means of the two averages sum to zero, so by the inequalities of Chebyshev and Markov $n^{-1}\sum_{i\le n} X_i = O_p\left(n^{-(p-1)/2}\right)$. Moreover, $\mathbb{E}\bar{y}^2 = 1/n$, so $\bar{y}^2 = O_p(n^{-1})$, and $\hat{\sigma}^2 = n^{-1}\sum_{i\le n} y_i^2 - \bar{y}^2$ gives*

$$\hat{\sigma}^2 - 1 = O_p\left(n^{-(p-1)/2}\right). \tag{24}$$

*In particular* $P(\hat{\sigma}^2 \geq 1/2) \to 1$*, and on this event* $\left|\hat{\sigma}^{-2} - 1\right| = \left|1 - \hat{\sigma}^2\right|/\hat{\sigma}^2 \leq 2\left|\hat{\sigma}^2 - 1\right|$*. Since* $n^{-(p-1)/2} \log\log n \to 0$*,*

$$1/\hat{\sigma}^2 - 1 = o_p(1/\log\log n). \tag{25}$$

Step 9: transfer to $R$. *By (11), for every set* $A$ *of divisions,*

$$\max_{k \in A} R^2(k) - \max_{k \in A} Z_k^2 = \left(1/\hat{\sigma}^2 - 1\right) \max_{k \in A} Z_k^2,$$

*which is* $o_p(1)$ *by (25) and (22). With* $A = A_j, j = 1, \ldots, m$*, Slutsky’s lemma transfers part (ii) of Proposition 5 from* $Z$ *to* $R$*. Part (i) follows: the limits* $G_j + 2\log p_j$ *in (ii) are independent with continuous laws, so ties among them have probability zero, and by the continuous mapping theorem and Lemma 4* $P(\arg\max_i \mathcal{M}_i = j) \to p_j/(p_1 + \ldots + p_m)$*.*

*For Theorem 1, let* $A$ *be the set of all divisions. By (23) with* $(a, b) = (-1, v)$*, the joint distribution function of* $\left(M_n, v_{\hat{k}}\right)$ *converges at every point to that of* $(G, V)$*, with* $V$ *uniform on* $[-1, 1]$ *and independent of* $G$*. The maximizer* $\hat{k}$ *is the same for* $Z$ *and* $R$*, and* $\max_k R^2(k) - b(T) = M_n + o_p(1)$*, so Slutsky’s lemma (van der Vaart (1998), Theorem 2.8) gives Theorem 1. Q.E.D.*

PROOF *of Corollary 1 Let* $\hat{c}_n := \log \hat{m}/\log n \in [0, 1)$*. Since* $\hat{m} \leq n/2$*,* $\left|u_{\hat{k}}\right| = \log((n - \hat{m})/\hat{m}) = \log n - \log \hat{m} + \log(1 - \hat{m}/n)$ *with* $|\log(1 - \hat{m}/n)| \leq \log 2$*, so*

$$\left|\hat{c}_n - \left(1 - \left|v_{\hat{k}}\right|\right)\right| = \left|\log \frac{\hat{m}}{\log} n - 1 + \frac{\log n - \log \hat{m} + \log(1 - \hat{m}/n)}{\log(n - 1)}\right| \leq \frac{1 + \log 2}{T_n}$$

*for* $n \geq 3$*, using* $0 \leq 1/T_n - 1/\log n \leq 1/((n - 1)T_n)$*. By Theorem 1,* $\left|v_{\hat{k}}\right| \xrightarrow{d} |V|$*, and* $1 - |V|$ *is uniform on* $[0, 1]$*, so* $\hat{c}_n \xrightarrow{d} 1 - |V|$ *by Slutsky’s lemma. A sequence of distribution functions converging pointwise to a continuous distribution function converges uniformly (van der Vaart (1998), Lemma 2.11), and* $\{\hat{m} \leq m\} =$

*$\{\hat{c}_n \leq \log m / \log n\}$ for every integer $m \geq 1$, which gives the display. The stated consequence is $m = \lfloor n^c \rfloor$ for $c < 1$; for $c = 1$, $P(\hat{m} \leq n) = 1$.* *Q.E.D.*

PROOF *of Proposition 7 The notation is that of the proof of Theorem 1. Write $\psi_0(u) := 2L(u) - L(u)/(L(u) + 1)$ with $L(u) = 2 \log\cosh(u/2)$, so that $L_k = L(u_k)$ and $R_{\text{pen}}(k) = R^2(k) - \psi_0(u_k)$ by (8), and with $U$ the process of Lemma 1 let*

$$Q_S := \sup_{|u| \leq S} \left(U(u)^2 - \psi_0(u)\right), \qquad Q := \sup_{u \in \mathbb{R}} \left(U(u)^2 - \psi_0(u)\right).$$

*$R$ is invariant under shifts and positive scalings of the outcomes and $\psi_0(u_k)$ does not involve them, so, as in Step 0 of that proof, let $\mathbb{E}y = 0$ and $\sigma = 1$.*

Step 1: the limit. *Since $\cosh(u/2) \geq e^{|u|/2}/2$ and $L/(L + 1) < 1$,*

$$\psi_0(u) \geq 2\,|u| - c_0, \qquad c_0 := 1 + 4 \log 2, \quad u \in \mathbb{R}. \tag{26}$$

*Fix $a \in \{1, 2\}$ and $M' \in \mathbb{R}$, and let $S > (c_0 + M')/2$. For $j \geq 0$ and $u \in [S + j, S + j + 1]$, $aU(u)^2 - \psi_0(u) \geq -M'$ requires $|U(u)| > x_j := \sqrt{(2(S + j) - c_0 - M')/a} > 0$, so by part (ii) of Lemma 2 with $\delta = 1$,*

$$P\left(\sup_{u \geq S} \left(aU(u)^2 - \psi_0(u)\right) \geq -M'\right) \leq \sum_{j \geq 0} P\left(\sup_{S+j \leq u \leq S+j+1} |U(u)| > x_j\right) \leq$$

$$\leq \sum_{j \geq 0} 2 \exp\left(-\frac{2(S + j) - c_0 - M'}{2ea}\right),$$

*which tends to zero as $S \to \infty$. The process $U(-\,\cdot)$ has the law of $U$, both being centered Gaussian with covariance $e^{-|u - u'|/2}$, and $\psi_0$ is symmetric, so the same holds for $u \leq -S$. Hence, for $a \in \{1, 2\}$,*

$$\lim_{S \to \infty} P\left(\sup_{|u| \geq S} \left(aU(u)^2 - \psi_0(u)\right) \geq -M'\right) = 0 \quad \text{for every } M' \in \mathbb{R}. \tag{27}$$

*The paths of $U^2 - \psi_0$ are continuous, so $Q_S$ is finite, and $Q_S \geq U(0)^2 - \psi_0(0) \geq 0$. Since $Q = \max\left(Q_S, \sup_{|u| \geq S}\left(U(u)^2 - \psi_0(u)\right)\right)$, $P(Q \neq Q_S) \leq$* $P\left(\sup_{|u|\geq S}(U(u)^2 - \psi_0(u)) \geq 0\right)$, *which tends to zero by (27) with* $a = 1$. *Hence* $Q$ *is finite almost surely and* $Q_S \to Q$ *in probability, so in distribution, as* $S \to \infty$. *The law of* $Q$ *depends only on the law of* $U$, *which is fixed.*

Step 2: the central window. *Fix* $S > 0$, *let* $K_S := \{k : |u_k| \leq S\}$ *and* $h_n := 4(1 + e^S)/n$. *Since* $|u_k| \leq S$ *if and only if* $t(-S) \leq k/n \leq t(S)$, *with* $t(-S) = 1/(1 + e^S)$, *for* $n$ *large* $K_S$ *is contained in the range* $[k_n, n - n^{1-2\varepsilon}]$ *of (14), and since* $u_{k+1} - u_k = \log(1 + 1/k) + \log(1 + 1/(n - k - 1)) \leq 1/k + 1/(n - k - 1)$, *every* $u \in [-S, S]$ *is within* $h_n$ *of some* $u_k$ *with* $k \in K_S$. *Since* $h_n \to 0$, $\max_{k \in K_S} f(u_k) \to \sup_{|u| \leq S} f(u)$ *for every continuous function* $f$. *The paths of* $U^2 - \psi_0$ *are continuous and* $U_n$ *has the law of* $U$ *for every* $n$, *so*

$$\max_{k \in K_S}\left(U_n(u_k)^2 - \psi_0(u_k)\right) - \sup_{|u| \leq S}\left(U_n(u)^2 - \psi_0(u)\right) = o_p(1).$$

*By (14),* $\max_{k \in K_S}\left|Z_k^2 - U_n(u_k)^2\right| = o_p(1)$. *By (11), on* $\{\hat{\sigma}^2 > 0\}$,

$$\max_{1 \leq k \leq n-1}\left|R^2(k) - Z_k^2\right| = \max_{1 \leq k \leq n-1} Z_k^2\left|1/\hat{\sigma}^2 - 1\right| =: \rho_n,$$

*and* $\rho_n = o_p(1)$ *by (22) and (25). Combining the three bounds,*

$$X_{n,S} := \max_{k \in K_S} R_{\text{pen}}(k) = \sup_{|u| \leq S}\left(U_n(u)^2 - \psi_0(u)\right) + o_p(1).$$

*The supremum has the law of* $Q_S$ *for every* $n$, *so* $X_{n,S} \xrightarrow{d} Q_S$ *as* $n \to \infty$ *by Slutsky’s lemma.*

Step 3: the ends. *By (13),* $Z_k^2 \leq 2U_n(u_k)^2 + 16\Xi^2$ *for* $1 \leq k \leq n/2$. *Every* $k$ *with* $u_k < -S$ *has* $k < n/2$, *so on* $\{\hat{\sigma}^2 > 0\}$

$$\max_{k:u_k<-S} R_{\text{pen}}(k) \leq \sup_{u \leq -S}\left(2U_n(u)^2 - \psi_0(u)\right) + 16\Xi^2 + \rho_n.$$

*Fix* $x \in \mathbb{R}$ *and* $\eta > 0$, *and choose* $M$ *with* $P(16\Xi^2 > M) < \eta$. *Then*

$$P\left(\max_{k:u_k<-S} R_{\text{pen}}(k) \geq x\right) \leq \eta + P(\rho_n > 1) +$$

$$+P\left(\sup_{u \leq -S}\left(2U(u)^2 - \psi_0(u)\right) \geq x - M - 1\right).$$

*The second term tends to zero as $n \to \infty$ and the third tends to zero as $S \to \infty$ by (27) with $a = 2$. By reversal and the symmetry of $\psi_0$, the same bound holds for the divisions with $u_k > S$. Since $\eta$ was arbitrary,*

$$\lim_{S \to \infty} \limsup_{n \to \infty} P\left( \max_{k \notin K_S} R_{\text{pen}}(k) \geq x \right) = 0 \quad \text{for every } x \in \mathbb{R}. \tag{28}$$

Step 4: conclusion. *Theorem 3.2 of Billingsley (1999) states: if $X_{n,S}$ and $Y_n$ are defined on a common probability space, $X_{n,S} \xrightarrow{d} Q_S$ as $n \to \infty$ for every $S$, $Q_S \xrightarrow{d} Q$ as $S \to \infty$, and $\lim_{S \to \infty} \limsup_{n \to \infty} P\left( \left| X_{n,S} - Y_n \right| \geq \eta \right) = 0$ for every $\eta > 0$, then $Y_n \xrightarrow{d} Q$. Let $Y_n := \max_{1 \leq k \leq n-1} R_{\text{pen}}(k) = \max\left( X_{n,S}, \max_{k \notin K_S} R_{\text{pen}}(k) \right)$. With $k_0 := \lfloor n/2 \rfloor$, $u_{k_0} \to 0$ and $\psi_0\left( u_{k_0} \right) \to \psi_0(0) = 0$, so for $n$ large $k_0 \in K_S$ and, since $R^2 \geq 0$, $X_{n,S} \geq R_{\text{pen}}(k_0) \geq -\psi_0\left( u_{k_0} \right) \geq -1$. Hence $Y_n \neq X_{n,S}$ only if $\max_{k \notin K_S} R_{\text{pen}}(k) > -1$, and $P\left( \left| X_{n,S} - Y_n \right| \geq \eta \right) \leq P\left( \max_{k \notin K_S} R_{\text{pen}}(k) \geq -1 \right)$, which satisfies the third condition by (28). Steps 1 and 2 give the first two, so $\max_k R_{\text{pen}}(k) \xrightarrow{d} Q$. Q.E.D.*

Proof *of Proposition 8 The notation is that of the proof of Proposition 7. Fix $S > 0$. By Step 4 of that proof, $\max_{k \in K_S} R_{\text{pen}}(k) \geq -1$ for $n$ large, so $\hat{k}_{\text{pen}} \in K_S$ unless $\max_{k \notin K_S} R_{\text{pen}}(k) \geq -1$. Since $k \in K_S$ if and only if $\alpha_S \leq k/n \leq 1 - \alpha_S$, with $\alpha_S := 1/\left(1 + e^S\right)$,*

$$\limsup_{n \to \infty} P\left( \hat{k}_{\text{pen}}/n \notin [\alpha_S, 1 - \alpha_S] \right) \leq \limsup_{n \to \infty} P\left( \max_{k \notin K_S} R_{\text{pen}}(k) \geq -1 \right),$$

*which tends to zero as $S \to \infty$ by (28) with $x = -1$. The probability $P\left( \alpha \leq \hat{k}_{\text{pen}}/n \leq 1 - \alpha \right)$ is nonincreasing in $\alpha$ and $\alpha_S \to 0$ as $S \to \infty$, which gives the first claim.*

*For the second, fix $c \in (0, 1)$ and $\alpha \in (0, 1/2)$. For $n$ large, $n^c < \alpha n$, and $\hat{m}_{\text{pen}} < \alpha n$ implies $\hat{k}_{\text{pen}}/n \notin [\alpha, 1 - \alpha]$, so*

$$\limsup_{n \to \infty} P\left( \hat{m}_{\text{pen}} \leq n^c \right) \leq 1 - \liminf_{n \to \infty} P\left( \alpha \leq \hat{k}_{\text{pen}}/n \leq 1 - \alpha \right),$$

*and the right-hand side tends to zero as $\alpha \to 0$ by the first claim. Q.E.D.*

Proof *of Proposition 6  The notation is that of the proofs of Theorem 1 and Proposition 7:* $\sigma = 1$, $Z_k$ *and (11), the copies* $U_n$ *of* $U$ *with (13) and (14),* $K_S = \{k : |u_k| \leq S\}$, $t(u) = e^u/(1 + e^u)$, *and* $\rho_n$. *Let* $C := -\inf_{L \geq 0}(\psi(L) - 2L) < \infty$, *so that, since* $L(u) = 2 \log\cosh(u/2) \geq |u| - 2\log 2$,

$$\psi(L(u)) \geq 2\,|u| - C - 4\log 2, \qquad u \in \mathbb{R}. \tag{29}$$

*Write* $Y(u) := U_n(u)^2 - \psi(L(u))$, *whose law does not depend on* $n$, *and* $Y_n(k) := R^2(k) - \psi(L_k)$, *so that* $\hat{k}_\psi$ *maximizes* $Y_n$.

Step 1: the ends. *For* $a > 0$ *and* $M \in \mathbb{R}$, *part (ii) of Lemma 2 with* $\delta = 1$ *gives, for* $S$ *with* $2S > M$,

$$P\left(\sup_{u \geq S}(aU(u)^2 - 2u) > -M\right) \leq$$

$$\leq \sum_{j \geq 0} P\left(\sup_{S+j \leq u \leq S+j+1} |U(u)| > \sqrt{(2(S+j) - M)/a}\right) \leq$$

$$\leq \sum_{j \geq 0} 2\exp\left(-\frac{2(S+j) - M}{2ea}\right),$$

*which tends to zero as* $S \to \infty$; *by symmetry the same holds for* $\sup_{u \leq -S}$. *By (13),* $Z_k^2 \leq 2U_n(u_k)^2 + 16\Xi^2$ *for* $1 \leq k \leq n/2$, *so by (11) and (29), on* $\{\hat{\sigma}^2 \geq 1/2\}$,

$$\max_{k:u_k<-S} Y_n(k) \leq \max_{k:u_k<-S}(2Z_k^2 - \psi(L_k)) \leq$$

$$\leq \sup_{u \leq -S}\left(4U_n(u)^2 - 2|u|\right) + 32\Xi^2 + C + 4\log 2.$$

*Since* $\hat{\sigma}^2 \to 1$ *in probability by (24), choosing* $M$ *with* $P(32\Xi^2 > M) < \eta$ *gives, as in Step 3 of the proof of Proposition 7, with the divisions* $u_k > S$ *handled by reversal,*

$$\lim_{S \to \infty} \limsup_{n \to \infty} P\left(\max_{k \notin K_S} Y_n(k) \geq x\right) = 0 \quad \text{for every } x \in \mathbb{R}, \tag{30}$$

*and, with* $a = 1$, $\sup_{|u| \geq S} Y(u) \to -\infty$ *in probability as* $S \to \infty$; *the supremum is nonincreasing in* $S$, *so the convergence is almost sure, and* $Y$, *which has continuous* *paths, attains its supremum on a compact set. Its maximizer $u^*$, which depends on $n$ through $U_n$ and has the same law for every $n$, is almost surely unique by assumption.*

Step 2: the central window. *Fix $S > 0$. By (14), $\max_{k \in K_S} \left| Z_k^2 - U_n(u_k)^2 \right| = o_p(1)$, and $\max_k \left| R^2(k) - Z_k^2 \right| = \rho_n = o_p(1)$. Hence*

$$\max_{k \in K_S} |Y_n(k) - Y(u_k)| = o_p(1). \tag{31}$$

*As in Step 2 of the proof of Proposition 7, $\max_{k \in K_S} Y(u_k) = \sup_{|u| \leq S} Y(u) + o_p(1)$.*

Step 3: convergence of the maximizer. *Fix $\delta \in (0, 1)$ and $\eta > 0$. For $S > 1$ let*

$$G_{\delta,S} := Y(u^*) - \sup\{Y(u) : |u| \leq S, |u - u^*| \geq \delta\},$$

*which is almost surely positive on $\{|u^*| \leq S - 1\}$ by uniqueness of $u^*$ and continuity of $Y$. Choose $S$ with $P(|u^*| > S - 1) < \eta$ and, by (30) with $x = -\psi(0) - 2 = -2$, with $\limsup_n P\left(\max_{k \notin K_S} Y_n(k) \geq -2\right) < \eta$; then choose $\gamma > 0$ with $P\left(0 < G_{\delta,S} \leq 4\gamma\right) < \eta$. Let $k_0 := \lfloor n/2 \rfloor$; $u_{k_0} \to 0$ and $\psi\left(L_{k_0}\right) \to \psi(0) = 0$, so $Y_n(k_0) \geq -\psi\left(L_{k_0}\right) \geq -1$ for $n$ large, and the maximizer satisfies $Y_n\left(\hat{k}_\psi\right) \geq -1$; hence $\hat{k}_\psi \in K_S$ unless $\max_{k \notin K_S} Y_n(k) \geq -1 > -2$. On the event*

$$\begin{aligned} E_n := \{|u^*| \leq S - 1\} \cap \{G_{\delta,S} > 4\gamma\} \cap \left\{\max_{k \in K_S} |Y_n(k) - Y(u_k)| < \gamma\right\} \cap \\ \cap \left\{\max_{k \in K_S} Y(u_k) > Y(u^*) - \gamma\right\} \cap \left\{\max_{k \notin K_S} Y_n(k) < -2\right\}, \end{aligned}$$

*some $k^* \in K_S$ has $Y(u_{k^*}) > Y(u^*) - \gamma$ and so $Y_n(k^*) > Y(u^*) - 2\gamma$, while every $k \in K_S$ with $|u_k - u^*| \geq \delta$ has $Y_n(k) \leq Y(u_k) + \gamma \leq Y(u^*) - 4\gamma + \gamma < Y_n(k^*)$; so $\left|u_{\hat{k}_\psi} - u^*\right| < \delta$ on $E_n$. On $\{|u^*| \leq S - 1\}$, $\sup_{|u| \leq S} Y(u) = Y(u^*)$, so by (31), Step 2 and the choices above, $\limsup_n P(E_n^c) \leq 3\eta$, and $\eta$ was arbitrary, so $u_{\hat{k}_\psi} - u^* \to 0$ in probability and $u_{\hat{k}_\psi} \xrightarrow{d} u^*$.*

Step 4: conclusion. *Since $\hat{k}_\psi/n = t\left(u_{\hat{k}_\psi}\right)$ and $t$ is continuous, $\hat{k}_\psi/n \xrightarrow{d} t(u^*)$, which is uniform on $(0, 1)$ when $u^*$ is standard logistic: $P(t(u^*) \leq x) = P(u^* \leq \log(x/(1 - x))) = x$. The uniform distribution function is continuous, so by*

*Pólya's theorem (van der Vaart (1998), Lemma 2.11)* $\sup_{0<x<1}\left|P\left(\hat{k}_\psi \leq xn\right) - x\right| = \sup_{0<x<1}\left|P\left(\hat{k}_\psi/n \leq x\right) - x\right| \to 0$. *Q.E.D.*

PROOF *of Proposition 9* *Assumption 1 implies the null hypothesis and* $\mathbb{E}|y|^\nu < \infty$ *for every* $\nu > 2$*, so Theorem 1 applies.*

*(i) First, the result is shown for* $K = 1$*. For the smallest leaf size, by Corollary 1 with* $2c$ *in place of* $c$*,* $P\left(\hat{m}_1 \leq n^{2c}\right) = P\left(\min\left(\hat{k}, n - \hat{k}\right) \leq n^{2c}\right) \to 2c$*.*

*For the maximum error, let* $\operatorname{err}(k) := \max\{|\bar{y}_L - \mu|, |\bar{y}_R - \mu|\}$ *for a division* $k$*, with* $\bar{y}_L$ *and* $\bar{y}_R$ *computed at* $k$*. By the triangle inequality,* $\operatorname{err}(k) \geq |\bar{y}_L - \bar{y}_R|/2$*. The identity*

$$\hat{\sigma}|R(k)| = \sqrt{\frac{k(n-k)}{n}}\,|\bar{y}_L - \bar{y}_R|$$

*links* $|R(k)|$ *to the difference of means through a factor* $\sqrt{k(n-k)/n}$ *that depends on the division alone: at a division whose smaller part has* $m$ *observations the factor is at most* $\sqrt{m}$*, so* $|\bar{y}_L - \bar{y}_R| \geq \hat{\sigma}|R(k)|/\sqrt{m}$*. At the maximizer* $\hat{k}$*,* $\left|R\left(\hat{k}\right)\right|$ *is bounded away from zero (it diverges, by Theorem 1), and by the first part the smaller of the two parts of the division* $\hat{k}$ *has at most* $n^{2c}$ *observations with probability about* $2c$*; on that event the error is at least of order* $n^{-c}$*, against the order* $n^{-1/2}$ *of a balanced division.*

*Formally,*

$$\hat{\sigma}^2 R^2(k) = \frac{k(n-k)}{n}\,(\bar{y}_L - \bar{y}_R)^2 \leq 4\min(k, n-k)\operatorname{err}(k)^2.$$

*At* $k = \hat{k}$*,* $R^2\left(\hat{k}\right) = \max_k R^2(k)$*, so on* $\left\{\min\left(\hat{k}, n - \hat{k}\right) \leq n^{2c}\right\}$*,* $\operatorname{err}\left(\hat{k}\right) \geq n^{-c}$ *unless* $\hat{\sigma}^2 \max_k R^2(k) < 4$*. Since* $b(T_n) \to \infty$*, Theorem 1 gives* $\max_k R^2(k) \to \infty$ *in probability, and* $\hat{\sigma}^2 \to \sigma^2 > 0$ *almost surely by the strong law of large numbers, so* $P\left(\hat{\sigma}^2 \max_k R^2(k) < 4\right) \to 0$ *and*

$$\begin{aligned}
\liminf_{n\to\infty} P\left(\operatorname{err}\left(\hat{k}\right) \geq n^{-c}\right) \geq \lim_{n\to\infty} P\left(\min\left(\hat{k}, n - \hat{k}\right) \leq n^{2c}\right) - \\
- \lim_{n\to\infty} P\left(\hat{\sigma}^2 \max_k R^2(k) < 4\right) = 2c.
\end{aligned}$$

Depth $K$. *The root is split at* $\hat{k}$*, and each of its two children is nonempty and is partitioned into the leaves it contains. Each child therefore contains a leaf, which is no larger than the child, so* $\hat{m}_K \leq \min\left(\hat{k}, n - \hat{k}\right)$*. The mean of a child is a weighted average of the means of the leaves it contains, so one of these leaf means is at least as far from* $\mu$ *as the child mean; hence* $\mathrm{err}_K \geq \mathrm{err}\left(\hat{k}\right)$*. The two claims of (i) follow from those for* $\min\left(\hat{k}, n - \hat{k}\right)$ *and* $\mathrm{err}\left(\hat{k}\right)$ *above.*

*(ii)* Depth one, any $\eta \geq 0$, under $\mathbb{E}|y|^{\nu} < \infty$. *Here* $\mathrm{err}_1 = \mathrm{err}\left(\hat{k}_{\mathrm{pen}}\right)$ *and* $\hat{m}_1 = \min\left(\hat{k}_{\mathrm{pen}}, n - \hat{k}_{\mathrm{pen}}\right)$*, where now* $\hat{k}_{\mathrm{pen}}$ *maximizes* $R^{\eta}_{\mathrm{pen}}$*. The notation is that of the proof of Proposition 7;* $R^{\eta}_{\mathrm{pen}}(k) = R^2(k) - (1 + \eta)\psi_0(u_k)$*. Let* $b := c + 1/2$*, so that* $2c < b < 1$*. Every division* $k$ *with* $\min(k, n - k) \leq n^b$ *has* $|u_k| \geq \log\left(\left(n - n^b\right)/n^b\right) \to \infty$*, so for every* $S > 0$ *and* $n$ *large it is not in* $K_S$*. With* $k_0 = \lfloor n/2 \rfloor$*,* $(1 + \eta)\psi_0\left(u_{k_0}\right) \to 0$*, so* $\max_k R^{\eta}_{\mathrm{pen}}(k) \geq R^{\eta}_{\mathrm{pen}}(k_0) \geq -1$ *for* $n$ *large, and since* $\psi_0 \geq 0$*,* $R^{\eta}_{\mathrm{pen}}(k) \leq R_{\mathrm{pen}}(k)$ *for every* $k$*. As* $R^{\eta}_{\mathrm{pen}}\left(\hat{k}_{\mathrm{pen}}\right) = \max_k R^{\eta}_{\mathrm{pen}}(k)$*,*

$$\limsup_{n \to \infty} P\left(\min\left(\hat{k}_{\mathrm{pen}}, n - \hat{k}_{\mathrm{pen}}\right) \leq n^b\right) \leq$$

$$\leq \limsup_{n \to \infty} P\left(\max_{k \notin K_S} R_{\mathrm{pen}}(k) \geq -1\right),$$

*which tends to zero as* $S \to \infty$ *by (28). Since* $n^{2c} \leq n^b$*, this gives the first claim.*

*For the second, write* $\bar{y}_L(k)$ *and* $\bar{y}_R(k)$ *for the means of the first* $k$ *and of the last* $n - k$ *observations, so that* $\mathrm{err}(k) = \max\{|\bar{y}_L(k) - \mu|, |\bar{y}_R(k) - \mu|\}$*. The Hájek–Rényi inequality (Hájek and Rényi (1955)) states that for independent* $X_1, X_2, \ldots$ *with mean zero and finite variances, and constants* $c_1 \geq c_2 \geq \ldots > 0$*,*

$$P\left(\max_{m \leq k \leq n} c_k |X_1 + \ldots + X_k| \geq x\right) \leq \frac{1}{x^2}\left(c_m^2 \sum_{i \leq m} \mathbb{E}X_i^2 + \sum_{k=m+1}^{n} c_k^2 \mathbb{E}X_k^2\right), x > 0.$$

*With* $X_i = y_{(i)} - \mu$ *and* $c_k = 1/k$ *the right-hand side is at most* $\sigma^2 x^{-2}\left(1/m + \sum_{k>m} k^{-2}\right) \leq 2\sigma^2/(mx^2)$*, which therefore bounds* $P\left(\max_{m \leq k \leq n} |\bar{y}_L(k) - \mu| \geq x\right)$*, and likewise* $P\left(\max_{m \leq j \leq n} |\bar{y}_R(n - j) - \mu| \geq x\right)$*, because* $y_{(n)}, y_{(n-1)}, \ldots$ *is again i.i.d. Let* $m := \lceil n^b \rceil$*. A division* $k$ *with* $\min(k, n - k) > n^b$ *has* $m \leq k \leq n$ *and* $m \leq n - k \leq n$*, so with* $x = n^{-c}$

$$P\left(\mathrm{err}\left(\hat{k}_{\mathrm{pen}}\right) \geq n^{-c}\right) \leq P\left(\min\left(\hat{k}_{\mathrm{pen}}, n - \hat{k}_{\mathrm{pen}}\right) \leq n^{b}\right) + \frac{4\sigma^2 n^{2c}}{m}.$$

*The first term tends to zero as shown above, and the second is at most* $4\sigma^2 n^{2c-b}$*, which tends to zero.*

General $K = K_n$, $\eta > 0$. *The notation is that of the proof of Proposition 7. The leaf sizes are unchanged by a shift and a positive scaling of the outcomes, and* $\mathrm{err}_K$ *is unchanged by a shift and multiplied by* $\sigma$ *under scaling, so let* $\mu = 0$ *and* $\sigma = 1$*. By (26),*

$$(1 + \eta)\psi_0(u) \geq 2(1 + \eta)\,|u| - (1 + \eta)c_0, \qquad u \in \mathbb{R}. \tag{32}$$

*Fix* $\varepsilon \in (0, \min(1/4, 1 - 2c))$*. Since* $n^{2c} \leq n^{1-\varepsilon}$*, the first claim follows from* $P(\hat{m}_K \leq n^{1-\varepsilon}) \to 0$*, which is shown in Steps 1 to 3; the second claim is Step 4. With the sample ordered by* $x$*, every node* $I$ *of the tree is a contiguous index block* $(k_1, k_2] := \{k_1 + 1, ..., k_2\}$ *of size* $n_I := k_2 - k_1$*. Within* $I = (k_1, k_2]$*, the division at* $k$ *(*$k_1 < k < k_2$*) splits* $I$ *into* $(k_1, k]$ *and* $(k, k_2]$ *of sizes* $k - k_1$ *and* $k_2 - k$*, with local log-odds* $u_I(k) := \log((k - k_1)/(k_2 - k))$ *and, with* $R_I$*,* $\hat{\sigma}_I$ *and* $L_k$ *of (8) computed from the observations in* $I$*, within-node penalized statistic*

$$R_{\mathrm{pen},I}(k) := R_I(k)^2 - (1 + \eta)\psi_0(u_I(k)) = Z_I \frac{(k)^2}{\hat{\sigma}_I^2} - (1 + \eta)\psi_0(u_I(k)),$$

*where*

$$Z_I(k) := \left|\left(S_k - S_{k_1}\right) - ((k - k_1)/n_I)\left(S_{k_2} - S_{k_1}\right)\right| / \sqrt{(k - k_1)(k_2 - k)/n_I}$$

*and* $\hat{\sigma}_I^2 := n_I^{-1} \sum_{i=k_1+1}^{k_2} \left(y_{(i)} - \bar{y}_I\right)^2$.

Step 1: deterministic midpoint bound and uniform variance consistency. *For any interval* $I = (k_1, k_2]$ *with* $n_I \geq n_0$*, let* $k_0(I) := k_1 + \lfloor n_I/2 \rfloor$*. Then* $u_I(k_0(I)) \to 0$ *as* $n_I \to \infty$*, so for* $n_0$ *large enough, every node* $I$ *with* $n_I \geq n_0$ *satisfies* $(1 + \eta)\psi_0(u_I(k_0(I))) \leq 1$ *and*

$$\max_{k_1 < k < k_2} R_{\mathrm{pen},I}(k) \geq R_{\mathrm{pen},I}(k_0(I)) \geq -1. \tag{33}$$

*By Assumption 1 (ii)* $\mathbb{E}y^4 < \infty$*, so the Hájek–Rényi inequality above with* $m = 1$ *and* $c_k = 1$ *for every* $k$ *(Kolmogorov's inequality), applied to* $X_i = y_{(i)}$ *and to* $X_i = y_{(i)}^2 - 1$*, gives* $\max_{1 \leq k \leq n} |S_k| = O_p\left(n^{1/2}\right)$ *and* $\max_{1 \leq k \leq n} \left| \sum_{i \leq k} \left( y_{(i)}^2 - 1 \right) \right| = O_p\left(n^{1/2}\right)$*. Differencing at* $k_2$ *and* $k_1$ *gives*

$$\sup_{I : n_I \geq n^{1-\varepsilon}} \left| \hat{\sigma}_I^2 - 1 \right| \leq \frac{2 \max_{k \leq n} \left| \sum_{i \leq k} \left( y_{(i)}^2 - 1 \right) \right|}{n^{1-\varepsilon}} + \frac{4 \max_{k \leq n} S_k^2}{n^{2(1-\varepsilon)}}, \tag{34}$$

*which is* $o_p(1)$ *because* $\varepsilon < 1/4$*.*

Step 2: uniform increment bound. *For any* $I = (k_1, k_2]$ *and* $k \in (k_1, k_2)$*, let* $m := \min(k - k_1, k_2 - k) \leq n_I/2$ *and* $p_I := m/n_I \in (0, 1/2]$*. When* $k = k_1 + m$*, writing the numerator of* $Z_I(k)$ *as* $\left| (1 - p_I)\left( S_{k_1+m} - S_{k_1} \right) - p_I \left( S_{k_2} - S_{k_1+m} \right) \right|$ *and dividing it by* $\sqrt{n_I p_I (1 - p_I)} = \sqrt{m(1 - p_I)} = \sqrt{(n_I - m) p_I}$ *yields*

$$Z_I(k) \leq \sqrt{1 - p_I} \, \frac{\left| S_{k_1+m} - S_{k_1} \right|}{\sqrt{m}} + \sqrt{p_I} \, \frac{\left| S_{k_2} - S_{k_1+m} \right|}{\sqrt{n_I - m}}, \tag{35}$$

*and symmetrically when* $k = k_2 - m$*. Both terms on the right-hand side of (35) are single increments* $\left| S_{a+\ell} - S_a \right| / \sqrt{\ell}$ *of the root partial sums. To bound these uniformly, fix* $\eta' > 0$ *and let*

$$M_{\eta'} := \max_{1 \leq \ell \leq n} \max_{0 \leq a \leq n-\ell} \left\{ \frac{\left| S_{a+\ell} - S_a \right|}{\sqrt{\ell}} - (1 + \eta') \sqrt{2 \log(n/\ell)} \right\} \geq 0,$$

*where the inequality follows from* $\ell = n$*. There are* $C, q > 0$ *that depend only on* $\eta'$ *such that*

$$P\left( M_{\eta'} > M \right) \leq C e^{-qM^2} \quad \text{for every } M \geq 0 \text{ and } n \geq 1.$$

*In particular,* $M_{\eta'} = O_p(1)$*.*

Maximal inequality. *For* $\lambda \in \mathbb{R}$ *and* $0 \leq a < n$ *the sequence* $e^{\lambda\left(S_{a+j} - S_a\right)}$*,* $j = 0, \ldots, n - a$*, is a positive submartingale, and* $\mathbb{E}e^{\lambda\left(S_{a+j} - S_a\right)} \leq e^{j\lambda^2/2}$ *by Assumption 1 (ii) and independence. As in the proof of part (ii) of Lemma 2, the maximum* *inequality for submartingales (Kallenberg (2021), Theorem 9.16), applied with $\lambda = \pm x/h$, gives*

$$P\left(\max_{j \le h,\ a+j \le n} \left|S_{a+j} - S_a\right| \ge x\right) \le 2e^{-x^2/(2h)}, \qquad h > 0, x \ge 0. \tag{36}$$

Grid argument. *Let $\beta := \eta'/(4(1+\eta'))$ and $\theta := 1 + \beta^2$. Then $\beta < 1/4$ and $\beta \le \eta'/4$, so $(1-\beta)(1+\eta') = 1 + 3\eta'/4 > \theta$, and $\kappa := ((1-\beta)(1+\eta')/\theta)^2 - 1 > 0$. For $i = 0, 1, \ldots$ let $h_i := n\theta^{-i}$ and $x_i := \sqrt{h_i/\theta}\left((1+\eta')\sqrt{2i\log\theta} + M\right)$.*

*Suppose $M_{\eta'} > M$, so that $\left|S_{a+\ell} - S_a\right| > \sqrt{\ell}\left((1+\eta')\sqrt{2\log(n/\ell)} + M\right)$ for some $\ell$ and $a$. Let $i$ be the integer with $\theta^i \le n/\ell < \theta^{i+1}$. Then $h_i/\theta < \ell \le h_i$ and $\log(n/\ell) \ge i\log\theta$, so $\left|S_{a+\ell} - S_a\right| > x_i$. Let $g$ be the largest number in $\{\lceil j\beta^2 h_i \rceil : j = 0, 1, \ldots\}$ with $g \le a$, so that $a - g < \beta^2 h_i$. Since $S_{a+\ell} - S_a = \left(S_{a+\ell} - S_g\right) - \left(S_a - S_g\right)$, either $\left|S_{a+\ell} - S_g\right| \ge (1-\beta)x_i$, where $a + \ell - g \le \theta h_i$, or $\left|S_a - S_g\right| \ge \beta x_i$, where $a - g \le \beta^2 h_i$. For given $i$ and $g$, by (36) with $h = \theta h_i$ and with $h = \beta^2 h_i$, one of the two occurs for some $a$ and $\ell$ with probability at most*

$$2\exp\left(-\frac{(1-\beta)^2 x_i^2}{2\theta h_i}\right) + 2\exp\left(-\frac{x_i^2}{2h_i}\right) \le 4\exp\left(-\frac{(1-\beta)^2 x_i^2}{2\theta h_i}\right) \le$$

$$\le 4\theta^{-(1+\kappa)i} e^{-qM^2}, \qquad q := \frac{(1-\beta)^2}{2\theta^2},$$

*where the last inequality uses $x_i^2 \ge (h_i/\theta)\left(2(1+\eta')^2 i\log\theta + M^2\right)$. For given $i$ there are at most $n/(\beta^2 h_i) + 1 \le 2\theta^i/\beta^2$ values of $g$, so*

$$P\left(M_{\eta'} > M\right) \le \sum_{i \ge 0} \frac{2\theta^i}{\beta^2} \cdot 4\theta^{-(1+\kappa)i} e^{-qM^2} = Ce^{-qM^2}, \qquad C := \frac{8}{\beta^2(1-\theta^{-\kappa})}.$$

Step 3: geometric-exponent induction across levels. *Define*

$$r := \frac{\eta}{4(1+\eta)} \in (0, 1/4), \qquad \alpha_0 := 0, \qquad \alpha_j := \varepsilon r^{K-j} \quad (j = 1, \ldots, K),$$

*so that $0 = \alpha_0 < \alpha_1 < \ldots < \alpha_K = \varepsilon$ and $\alpha_{j-1} \le r\alpha_j$ for all $j = 1, \ldots, K$. For any level $j \in \{1, \ldots, K\}$, any node $I = (k_1, k_2]$ with $n_I \ge n^{1-\alpha_{j-1}}$, and any split $k \in$* $(k_1, k_2)$ *whose smaller child has size* $m = \min(k - k_1, k_2 - k) \le n^{1-\alpha_j}$, *we have* $\alpha_j \log n \le \log(n/m)$, *hence* $\alpha_{j-1} \log n \le r \log(n/m)$, *and therefore*

$$
\begin{gathered}
|u_I(k)| = \log \frac{n_I - m}{m} \ge \log(n/m) - \alpha_{j-1} \log n - \log 2 \ge \\
\ge (1 - r) \log(n/m) - \log 2.
\end{gathered}
$$

*Since* $2(1 + \eta)(1 - r) = 2 + 3\eta/2$, *(32) with* $C_\eta := (1 + \eta)(c_0 + 2 \log 2)$ *gives*

$$
(1 + \eta)\psi_0(u_I(k)) \ge \left(2 + \frac{3\eta}{2}\right) \log(n/m) - C_\eta. \tag{37}
$$

*Meanwhile,* $n_I - m \ge m$, *so by the definition of* $M_{\eta'}$ *both increments in (35) are at most* $(1 + \eta')\sqrt{2 \log(n/m)} + M_{\eta'}$, *and*

$$
Z_I(k) \le (1 + \sqrt{p_I})\left((1 + \eta')\sqrt{2 \log(n/m)} + M_{\eta'}\right).
$$

*Here* $p_I = (m/n)(n/n_I) \le (m/n)^{1-r}$, *because* $\log(n/n_I) \le \alpha_{j-1} \log n \le r \log(n/m)$. *Choose* $\eta' := \sqrt{1 + \eta/2} - 1 > 0$, *so that* $(1 + \eta')^2 = 1 + \eta/2$. *Then*

$$
\begin{gathered}
\left((1 + \eta')\sqrt{2 \log(n/m)} + M_{\eta'}\right)^2 = \\
= (2 + \eta) \log(n/m) + 2(1 + \eta') M_{\eta'} \sqrt{2 \log(n/m)} + M_{\eta'}^2 \le \\
\le \left(2 + \frac{5\eta}{4}\right) \log(n/m) + \left(1 + \frac{8(1 + \eta')^2}{\eta}\right) M_{\eta'}^2,
\end{gathered}
$$

*using* $2AB \le \delta A^2 + B^2/\delta$ *with* $A = \sqrt{2 \log(n/m)}$, $B = (1 + \eta') M_{\eta'}$ *and* $\delta = \eta/8$. *Let*

$$
\rho_n' := \max \frac{(1 + \sqrt{p_I})^2}{\hat{\sigma}_I^2} - 1,
$$

*the maximum being over every* $j \in \{1, \ldots, K\}$, *every* $I$ *with* $n_I \ge n^{1-\alpha_{j-1}}$, *and every* $k$ *with* $m \le n^{1-\alpha_j}$. *The condition* $r^{-K} = o(\log n)$ *of part (ii) gives* $\alpha_1 \log n = \varepsilon r^{K-1} \log n \to \infty$, *so* $p_I \le n^{-(1-r)\alpha_1} \to 0$ *uniformly in these* $(j, I, k)$, *and* $\rho_n' = o_p(1)$ *by (34); the condition holds for every fixed* $K$. *If* $\rho_n' \le \eta/(16 + 10\eta)$, *then* $R_I(k)^2 = Z_I(k)^2/\hat{\sigma}_I^2$ *is at most*

$$(1+\rho'_n)\left((1+\eta')\sqrt{2\log(n/m)}+M_{\eta'}\right)^2 \le$$

$$\le \left(2+\frac{11\eta}{8}\right)\log(n/m)+2\left(1+\frac{8(1+\eta')^2}{\eta}\right)M_{\eta'}^2,$$

*and subtracting (37) gives, simultaneously for these* $(j, I, k)$,

$$R_{\mathrm{pen},I}(k) \le -\frac{\eta}{8}\log(n/m)+M_n^* \le -\frac{\eta}{8}\alpha_1\log n+M_n^*,$$

$$M_n^* := 2\left(1+\frac{8(1+\eta')^2}{\eta}\right)M_{\eta'}^2+C_\eta.$$

*Since* $M_n^* = O_p(1)$ *and* $\alpha_1 \log n \to \infty$, *the event*

$$\Omega_n := \left\{\rho'_n \le \frac{\eta}{16+10\eta}\right\} \cap \left\{-\frac{\eta}{8}\alpha_1\log n+M_n^* < -1\right\}$$

*satisfies* $P(\Omega_n) \to 1$. *On* $\Omega_n$, *by (33) no node* $I$ *with* $n_I \ge n^{1-\alpha_{j-1}}$ *can select a split with* $m \le n^{1-\alpha_j}$; *induction on* $j = 1, \ldots, K$ *starting from the root* $(0, n]$ ($n_{(0,n]} = n = n^{1-\alpha_0}$) *then gives* $\hat{m}_K > n^{1-\alpha_K} = n^{1-\varepsilon}$ *on* $\Omega_n$, *so* $P(\hat{m}_K \le n^{1-\varepsilon}) \to 0$.

Step 4: the depth-$K$ estimator. *A leaf* $I = (k_1, k_2]$ *predicts* $\bar{y}_I = \left(S_{k_2} - S_{k_1}\right)/n_I$. *By Assumption 1 (ii) and independence,* $\mathbb{E}\exp\left(\lambda\left(S_{k_2} - S_{k_1}\right)\right) \le \exp(n_I\lambda^2/2)$ *for every* $\lambda \in \mathbb{R}$, *so* $P(|\bar{y}_I| \ge t) \le 2\exp(-n_I t^2/2)$ *for every block* $I$ *and* $t \ge 0$. *There are at most* $(n+1)^2$ *blocks, so*

$$P(|\bar{y}_I| \ge n^{-c} \text{ for some block } I \text{ with } n_I > n^{1-\varepsilon}) \le$$

$$\le 2(n+1)^2\exp(-n^{1-\varepsilon-2c}/2) \to 0,$$

*since* $2c < 1-\varepsilon$. *On* $\{\hat{m}_K > n^{1-\varepsilon}\}$ *every leaf is such a block, so* $P(\mathrm{err}_K \ge n^{-c}) \le P(\hat{m}_K \le n^{1-\varepsilon}) + o(1) \to 0$ *by Step 3.* *Q.E.D.*

## B. COMPUTATION OF THE LEVELING PENALTY

The leveling penalty $\psi^*$ in Figure 3 is computed by solving the limit problem (10) for the values of $\psi$ on a grid $u_j = jh, j = -J, \ldots, J$, with $Jh = 13$. The maximum of $U(u)^2 - \psi(L(u))$ is taken over all $u \in [-13, 13]$, not only over the grid points. On the grid,

$U_j := U(u_j)$ is a stationary Gaussian AR(1) sequence with correlation $e^{-h/2}$ between neighbors:

$$U_{j+1} = e^{-h/2} U_j + \sqrt{1 - e^{-h}}\, \varepsilon_{j+1},$$

where $\varepsilon_{j+1} \sim \mathcal{N}(0, 1)$ are i.i.d. and $\varepsilon_{j+1}$ is independent of $U_i$ for all $i \leq j$.

*Distribution of the maximizer.* For a given penalty $\psi$, let $u^* := \arg\max_{u \in [-13,13]} \left(U(u)^2 - \psi(L(u))\right)$, and let

$$H_j^+(v, c) := P\left( \max_{u \geq u_j} \left(U(u)^2 - \psi(L(u))\right) \leq c \,\middle|\, U_j = v \right),$$

$$H_j^-(v, c) := P\left( \max_{u \leq u_j} \left(U(u)^2 - \psi(L(u))\right) \leq c \,\middle|\, U_j = v \right).$$

Then

$$u^* > u_j \quad \Longleftrightarrow \quad \max_{u \geq u_j} \left(U(u)^2 - \psi(L(u))\right) > \max_{u \leq u_j} \left(U(u)^2 - \psi(L(u))\right).$$

By the Markov property of $U$, these two maxima are independent given $U_j$, so

$$P\left(u^* > u_j\right) = \int \varphi(v) \int H_j^-(v, c)\, d_c H_j^+(v, c)\, dv,$$

where $\varphi$ is the standard normal density.

For every fixed $c$, the function $H_j^+(\cdot, c)$ is computed from $H_{j+1}^+(\cdot, c)$. The condition $U(u)^2 - \psi(L(u)) \leq c$ is equivalent to $|U(u)| \leq \zeta(u, c)$, where

$$\zeta(u, c) := \sqrt{c + \psi(L(u))}, \qquad \zeta_j(c) := \zeta(u_j, c).$$

Given $U_j = v$, $U_{j+1}$ is normal with mean $e^{-h/2} v$ and variance $1 - e^{-h}$. Hence, for $j = J - 1, J - 2, \ldots, -J$ and $|v| \leq \zeta_j(c)$,

$$H_j^+(v, c) = \int_{|w| \leq \zeta_{j+1}(c)} H_{j+1}^+(w, c)\, q_j(v, w, c) \frac{1}{\sqrt{1 - e^{-h}}} \varphi\left( \frac{w - e^{-h/2} v}{\sqrt{1 - e^{-h}}} \right) dw,$$

and $H_j^+(v, c) = 0$ for $|v| > \zeta_j(c)$, where

$$q_j(v, w, c) := P\left( \max_{u_j \leq u \leq u_{j+1}} \left(|U(u)| - \zeta(u, c)\right) \leq 0 \,\middle|\, U_j = v, U_{j+1} = w \right).$$

To compute $q_j$, let $t_j := e^{u_j}$ and let $W$ be a Brownian motion such that $U(u) = e^{-u/2} W(e^u)$. Then

$$
\begin{aligned}
q_j(v, w, c) = P\Bigg( \max_{t_j \le t \le t_{j+1}} \Big( |W(t)| - \sqrt{t}\, \zeta(\log t, c) \Big) \le 0 \;\Bigg| \\
W(t_j) = \sqrt{t_j} v, W(t_{j+1}) = \sqrt{t_{j+1}} w \Bigg).
\end{aligned}
$$

The function $\sqrt{t}\, \zeta(\log t, c)$ is replaced by the linear function with the same values at $t_j$ and $t_{j+1}$:

$$
\ell_j(t, c) := \frac{(t_{j+1} - t)\sqrt{t_j}\, \zeta_j(c) + (t - t_j)\sqrt{t_{j+1}}\, \zeta_{j+1}(c)}{t_{j+1} - t_j}.
$$

Given its values at $t_j$ and $t_{j+1}$, $W$ is a Brownian bridge on $[t_j, t_{j+1}]$, and the probability that it stays between $-\ell_j(t, c)$ and $\ell_j(t, c)$ is given by Theorem 1 of Wang and Pötzelberger (2007). For $|v| \le \zeta_j(c)$ and $|w| \le \zeta_{j+1}(c)$, this gives

$$
\begin{aligned}
q_j(v, w, c) \approx {} & \sum_{k=0,\pm 2,\pm 4,\ldots} \exp\left( -\frac{k^2 \zeta_j(c) \zeta_{j+1}(c) + k\big(\zeta_j(c) w - \zeta_{j+1}(c) v\big)}{\sinh(h/2)} \right) \\
& - \sum_{k=\pm 1,\pm 3,\ldots} \exp\left( -\frac{\big(k\zeta_j(c) - v\big)\big(k\zeta_{j+1}(c) - w\big)}{\sinh(h/2)} \right),
\end{aligned}
$$

where the approximation comes only from replacing $\sqrt{t}\, \zeta(\log t, c)$ by $\ell_j(t, c)$. In the computations, the series is truncated at $|k| \le 1$, and $q_j(v, w, c)$ is set to zero where the truncated series is negative.

The computation goes backward in $j$, starting from $H_J^+(v, c) = 1\{|v| \le \zeta_J(c)\}$, on a grid of values $v$ with step $0.05$ and a grid of values $\sqrt{c}$ with step $0.03$.

$H_j^-$ does not require a separate computation. The process $U$ is Gaussian with correlations that depend only on the distance between the points, so it has the same distribution in reverse order. For example, the pair $(U_{j-1}, U_j)$ is bivariate normal with zero means, unit variances and correlation $e^{-h/2}$. This distribution is symmetric in its two arguments, so conditioning on the next value gives the same distribution as conditioning on the previous one:

$$
U_j \mid U_{j-1} = v \sim \mathcal{N}\big(e^{-h/2} v, 1 - e^{-h}\big) \quad \text{and} \quad U_{j-1} \mid U_j = v \sim \mathcal{N}\big(e^{-h/2} v, 1 - e^{-h}\big).
$$

Since also $u_{-j} = -u_j$ and $L(-u) = L(u)$, the points to the left of $u_j$ can be replaced by the points to the right of $u_{-j}$, so $H_j^-(v, c) = H_{-j}^+(v, c)$.

*Iteration.* Let $m_j := u_j + h/2$ be the midpoint of the interval $[u_j, u_{j+1}]$, and let

$$
\begin{aligned}
\pi_j &:= P\big(u^* > u_j\big) - P\big(u^* > u_{j+1}\big), \\
\pi_j^* &:= \frac{1}{1 + e^{-u_{j+1}}} - \frac{1}{1 + e^{-u_j}}, \\
r_j &:= \log\big(\pi_j / \pi_j^*\big), \\
\overline{r}_j &:= \frac{\sum_{|m_i| \leq 12} e^{-(m_i - u_j)^2 / (2 \cdot 0.3^2)} r_i}{\sum_{|m_i| \leq 12} e^{-(m_i - u_j)^2 / (2 \cdot 0.3^2)}}.
\end{aligned}
$$

Here $\pi_j$ is the computed probability that the maximizer falls between $u_j$ and $u_{j+1}$, and $\pi_j^*$ is its target, the probability of the same interval under the standard logistic distribution. Each step replaces $\psi(L(u_j))$ by

$$
\begin{cases}
\psi(L(u_j)) + \overline{r}_j - \overline{r}_0 & \text{if } |u_j| \leq 12 \\
\psi(L(12)) + 2\big(L(u_j) - L(12)\big) & \text{if } |u_j| > 12
\end{cases}
$$

where subtracting $\overline{r}_0$ keeps $\psi(0) = 0$. Intuitively, the penalty rises where the maximizer falls too often and declines where it falls too rarely, and the penalty stops changing only when the computed probabilities equal the target. The averaging prevents neighboring intervals, whose values of $U$ are strongly correlated, from being corrected in opposite directions. For $|u_j| > 12$ the penalty continues from its updated value at $|u| = 12$ with slope $2$ in $L$, because the truncation of the grid distorts the computed probabilities there. The same rule applies to the starting penalty.

The iteration follows the one that Berry, Levinsohn, and Pakes (1995) use to invert market shares. In terms of discrete choice models, the intervals between the grid points are the alternatives, the utility of an alternative is the maximum of $U(u)^2 - \psi(L(u))$ over the interval, $\delta_j := -\psi(L(u_j))$ is its systematic part, and $\pi_j$ is the probability that it is chosen. To find the $\delta_j$ under which the choice probabilities equal $\pi_j^*$, Berry, Levinsohn, and Pakes (1995) replace $\delta_j$ by

$$
\delta_j + \log \pi_j^* - \log \pi_j = \delta_j - r_j.
$$

Since $\delta_j = -\psi(L(u_j))$, this step replaces $\psi(L(u_j))$ by $\psi(L(u_j)) + r_j$. The step above differs from it by the averaging of $r_j$ and by the shift $\overline{r}_0$.

The iteration starts from the approximate penalty of Definition 3 on the grid with $h = 0.1$, and on each finer grid it starts from the solution on the previous grid, interpolated by a cubic spline. Fifteen steps are made on each grid, after which $|r_j - \overline{r}_0| <$ 0.001 for $|m_j| \leq 10$. Let $\psi_h$ be the penalty obtained on the grid with step $h$. The step is halved until $\sup_{|u| \leq 10} |\psi_h(L(u)) - \psi_{2h}(L(u))| < 0.002$, which happens at $h = 0.025$. Figure 3 shows the penalty for $|u| \leq 10$ only, because close to $|u| = 12$ the computed probabilities are distorted by the truncation.

The result does not depend on the starting penalty: on the grids with $h = 0.1$ and $h = 0.05$, starting from $\psi = 0$ or $\psi = 3L$ for $|u| \leq 12$ changes the penalty after fifteen steps by less than 0.002 for $|u| \leq 10$. As a check, in $2 \cdot 10^7$ simulated paths of $U$ the frequencies of $|u^*| > x$ for $x = 1, \ldots, 10$ are within 2.4 simulation standard errors of the logistic probabilities. For $x = 9$ and 10 the computed probabilities are themselves lower than the logistic ones, by 2% and 4%, because the maximizer is restricted to $|u| \leq 13$.

## C. OTHER ERROR DISTRIBUTIONS

The penalized maximizer $\hat{k}_{\text{pen}}$ is close to uniform in the interior of the sample for all error distributions considered, while heavy-tailed and skewed errors leave some excess at the extreme ends (Figure 9). The design is that of Section 6 under the null, with eight distributions of $u_i$: normal, $t$ with five and three degrees of freedom, exponential, chi-squared with one degree of freedom, lognormal, Pareto with index 2.5, and Bernoulli with $p = 0.05$. The mean and the variance of $u_i$ do not matter, because $R(k)$ is invariant to shifts and positive scaling of the outcomes.

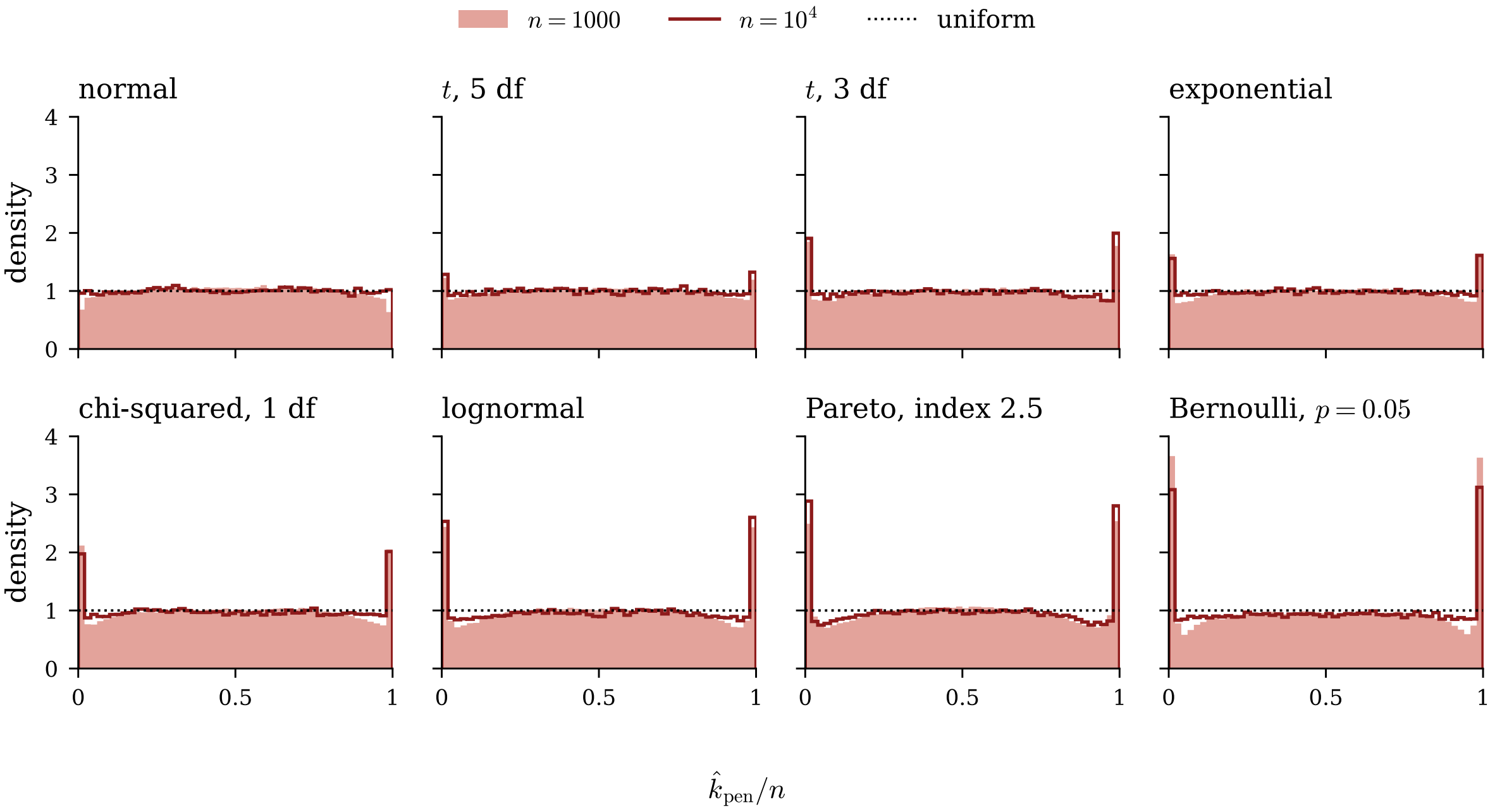

Figure 9: Density of $\hat{k}_{\text{pen}}/n$ under the null for eight error distributions; bins of width 0.02, 200,000 replications at $n = 1000$ and 60,000 at $n = 10^4$. Dotted: the uniform density.

The excess at the ends is caused by outliers. Near the ends, $R(k)$ averages only a few observations on one side; for instance, $R^2(1) = n/(n-1)\left(y_{(1)} - \bar{y}\right)^2/\hat{\sigma}^2$, so a single outlier can outweigh the penalty. The excess vanishes in the limit, which is the same for all these distributions, but slowly: for the lognormal and Pareto errors it is no smaller at $n = 10^4$ than at $n = 1000$. No penalty that depends on $k/n$ alone removes it for every distribution, because its size depends on the tails of the errors; with the exact leveling penalty $\psi^*$ in place of the penalty of Definition 3, it is smaller, but most of it remains for the skewed and heavy-tailed errors. Excluding a few divisions at each end would remove most of it, at the cost of a tuning parameter.